# Thermomechanical Anisotropy in Megluminium-Silicate Hybrid Bragg Stacks

Simon Freund[1,#], Ingmar Pietsch[1,#], Durgesh Karajgaonkar[2,#], Daniel Friedrich[1], Sabine Rosenfeldt[1,3], Eva M. Herzig[4], Bartlomiej Graczykowski[2]*, Josef Breu[1,3,5,6]*, Markus Retsch[1,3,5,6,7]*

1 Faculty of Biology, Chemistry & Earth sciences, University of Bayreuth, Universitätsstraße 30, Bayreuth, 95447, Germany

2 Faculty of Physics and Astronomy, Adam Mickiewicz University, Uniwersytetu Poznanskiego 2, Poznan 61-614, Poland

3 Bavarian Polymer Institute (BPI), University of Bayreuth, Universitätsstraße 30, Bayreuth, 95447, Germany

4 Dynamics and Structure Formation – Herzig Group, University of Bayreuth, Bayreuth, 95447, Germany

5 Bavarian Center for Battery Technology (BayBatt), Bayreuth, 95448, Germany

6 Bayreuth Centre for Colloids and Interfaces (BZKG), University of Bayreuth, Universitätsstraße 30, Bayreuth, 95447, Germany

7 Bayreuth Institute for Macromolecular Research (BIMF), University of Bayreuth, Universitätsstraße 30, Bayreuth, 95447, Germany

# contributed equally

# Abstract

Nanosheet-based materials have attracted increasing interest for thermal management applications owing to their highly anisotropic heat transport properties. However, disentangling the contributions of intrinsic nanosheet conductivity and interfacial thermal resistance remains a key challenge in understanding and controlling thermal transport. Here, we systematically investigate the thermal conductivity anisotropy and acoustic phonon velocities of highly ordered Bragg stack films assembled from three layered silicates—Ilerite, Kenyaite, and Hectorite—with megluminium as a common organic interlayer cation. Prepared through gentle delamination via one-dimensional dissolution, these dense, homogeneous films with well-defined periodic stacking provide an ideal model system for elucidating structure–property relationships in nanosheet assemblies. The measured thermal conductivity anisotropies vary substantially, ranging from 20.6 for Hectorite to 2.7 for Ilerite. We demonstrate that in-plane thermal conductivity follows a parallel-resistor effective medium model driven by heat transport within the nanosheets, as evidenced by acoustic phonon velocity measurements. In contrast, cross-plane thermal transport is additionally governed by thermal resistances at the nanosheet–interlayer interfaces, which depend strongly on the nanosheet surface chemistry. While pronounced interfacial resistances suppress cross-plane conductivity in Hectorite Bragg stacks, this contribution becomes negligible in Ilerite Bragg stacks. These findings establish the combined roles of intrinsic phonon transport and interfacial interactions in determining thermal anisotropy and highlight nanosheet selection and surface chemistry as effective parameters for tailoring directional heat transport in layered materials.

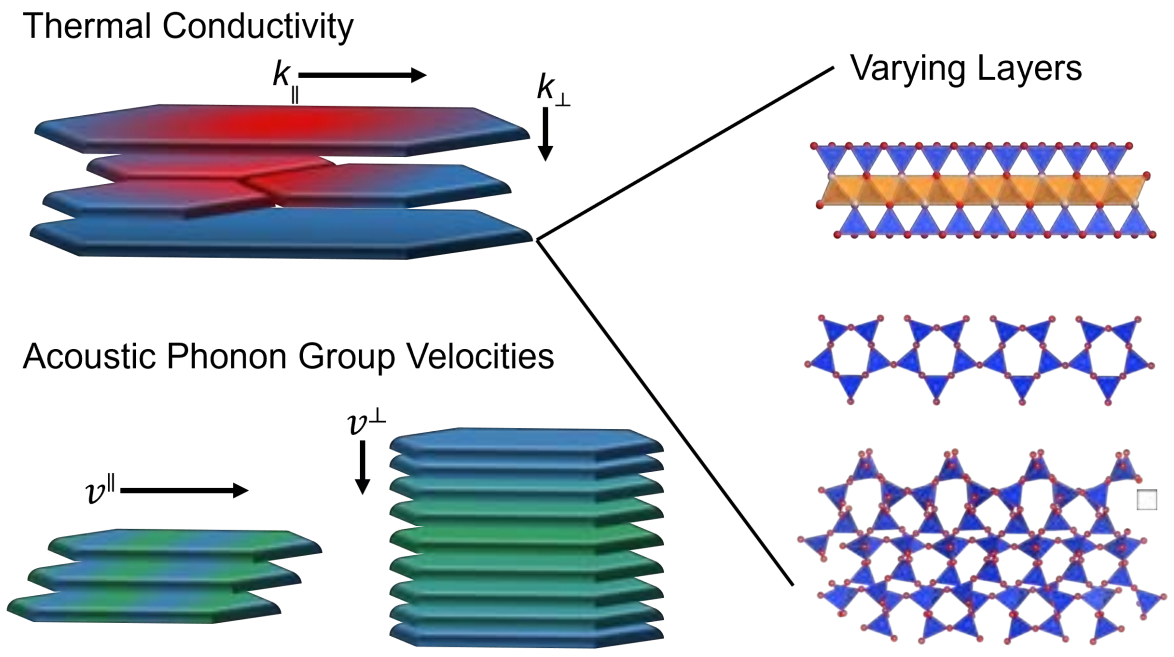

# 1. Introduction

With ever-increasing energy demand, novel methods for managing the main by-product heat are required to keep systems operational. This challenge arises at the macroscopic scale. In electric vehicles, batteries require a certain operational temperature to allow $Li^+$ migration, but higher temperatures (> 40 °C) are connected to capacity loss and accelerated degradation. Waste heat must therefore be directed away from battery pouches to prevent overheating and thermal runaway.[1, 2] Heat Management is equally critical at the nanoscopic scale. As integrated circuit devices continuously shrink, more calculations are performed in the same space, generating more waste heat, that must be removed before power is throttled. Especially here, microscopic hot spots can arise with drastic temperature gradients to their surroundings.[3, 4]

Two-dimensional (2D) materials, with their inherently anisotropic bonding, are promising candidates for directing heat away from local hot spots along defined paths. Strong, often partially covalent, bonds in-plane and weak van der Waals or Coulombic interactions cross-plane (along the stacking direction) govern the physicochemical properties of 2D materials. Heat, transported via phonons (and electrons in the case of electrically conductive materials), follows this anisotropy and spreads far faster along the in-plane direction than cross-plane in 2D materials.[3-5] Graphite, hexagonal boron nitride, and molybdenum disulfide are known for their high in-plane conductivities, with values of 2000,[6, 7] 400,[8] and 80[9, 10] $Wm^{-1}K^{-1}$, and anisotropies of 300, 20, 16, both respectively.

Leveraging their weak adhesion between the layers, 2D materials can also be disassembled into thinner stacks or even individual layers called nanosheets. Their macroscopic performance depends on the integrity of the aspect ratio of the individual 2D nanosheets and two distinct preparative routes must be distinguished. During exfoliation, strong shear forces are applied to cleave the crystals along the stacking direction, leading to nanosheets of limited lateral sizes, as well as multilayers, and potentially defects at the basal surfaces.[11, 12] Contrary to exfoliation, delamination via 1D dissolution is a gentle, spontaneous, thermodynamic process in which initially attractive Coulomb forces are reversed to repulsive, and the sheets separate on their own, retaining their size and surface chemistry.[11] Restacking of these nanosheets enables the fabrication of macroscopic monodomain films, comprised of largely overlapping monolayers in random orientation. In the case of $MoS_2$, such turbostratically stacked nanosheets showed increased anisotropic thermal transport due to the loss of interlayer crystallinity.[13] Additionally, composites prepared from nanosheets and polymers may bridge high thermal conductivity with mechanical stability.[14-19] Here, the mismatch between highly thermally conducting fillers in the weakly conducting polymer matrix leads to great thermal resistance at the interfaces.[20, 21] High filler loadings are, therefore, required to generate percolating paths for appreciable heat transport, or contact resistances need to be decreased by strong interfacial bonds. Understanding the effects of surface chemistry at soft-hard interfaces requires model systems with defined crystalline surfaces.

Synthetic fluorohectorite $Na_{0.5}[Mg_{2.5}Li_{0.5}Si_4O_{10}F_2]$, belonging to the class of smectic clays, fully delaminates in water, leading to high-aspect-ratio nanosheets of 1 nm thickness and 20 µm in lateral size.[22] Casting films of this material leads to monodomain Bragg stacks with perfect periodic stacking in one direction, which show appreciable in-plane (5.7 $Wm^{-1}K^{-1}$) and low cross-plane thermal conductivity (0.2 $Wm^{-1}K^{-1}$).[23] Intercalation of soft polymers in the interlayer space of the hard silicate leads to an additional reduction in cross-plane conduction, but only slightly lowers in-plane conduction. This effect can be explained as an effective-medium phenomenon in-plane, where the nanosheet fraction dominates thermal transport, while soft-hard interfaces lead to phonon scattering cross-plane.[24, 25] Thus, substantial thermal anisotropies can be obtained by designing Bragg stack materials with favorable nanosheet and interface properties. To fully leverage the potential of this material system, fundamental knowledge of the complex interplay of influences affecting the thermal properties is required.

In this work, we aim to identify the main drivers of thermal anisotropy in Bragg stacks by systematically varying nanosheet properties and comparing them with previous studies of similar materials. The thermal and acoustic properties of Bragg stacks of Hectorite (Hc) are compared with two hydrous layer silicates, Ilerite (Il, also labeled RUB-18 or octosilicate, $Na[Si_4O_8(OH)]·4H_2O$) and Kenyaite $Na[Si_{10}O_{20}(OH)]·4H_2O$ (Ke), to gain insights into how the layer structure and surface chemistry impact anisotropy. Similar to Hectorite, Il and Ke can be delaminated by 1D dissolution once ion exchanged with an organocation.

# 2. Results

## 2.1 Structural Considerations

Hectorite (Hc) is a 2:1 layered silicate with two tetrahedral layers (TL) and a brucitic octahedral layer (OL) sandwiched in between (Fig. 1A). $SiO_4$ tetrahedra are connected in a hexagonal arrangement via three oxygen bridges and bound to edge sharing $MgO_4F_2$ octahedra in the OL via the fourth apical oxygen. Due to isomorphic substitution of $Li^+$ for $Mg^{2+}$ in the OL, a permanent negative charge is generated in the layer, which is neutralized by interlayer cations.[26] One layer is 9.6 Å thick. For Ilerite (Il) and Kenyaite (Ke), the layers consist only of corner sharing $SiO_4$-tetrahedra in different arrangements.[27, 28] The side- and top-view images (Fig. 1A) illustrate the different arrangements and covalent linkage among the $SiO_4$ tetrahedra. Partial deprotonation of surface silanol groups leads to a negative layer charge, compensated by interlayer cations. This contrasts with Hc, where no silanol groups are exposed at the basal plane. While the primary building units of both, Il and Ke, are $SiO_4$ tetrahedra, layers of Il are more symmetrical and thinner at 7.1 Å than layers of Ke at 15.9 Å.

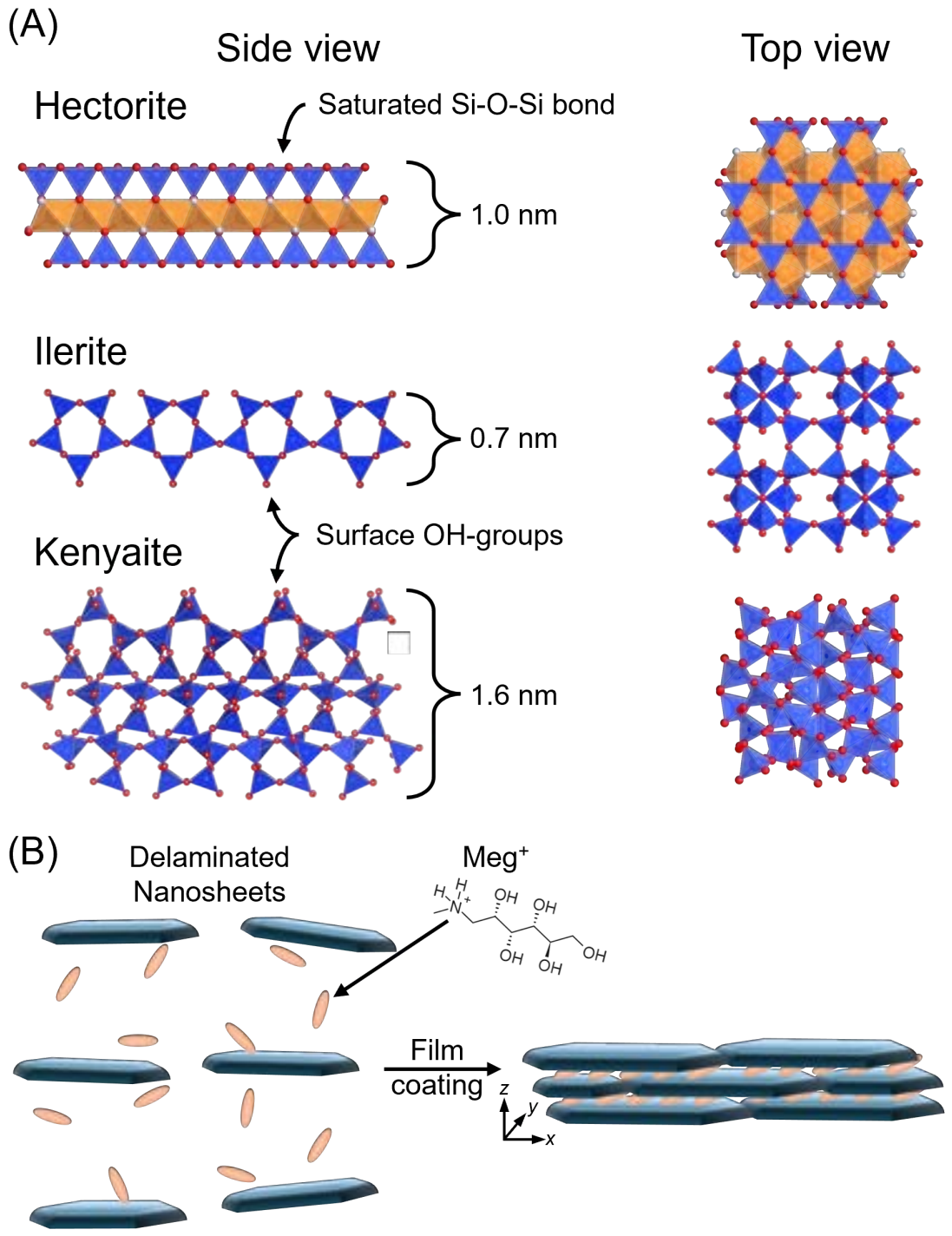

Figure 1: (A) Top- and side-view structures of layered silicates: Hectorite, Ilerite, and Kenyaite; (B) Self-assembly of megluminium-assisted delamination of silicate sheets leads to turbostratic Bragg stacks with a strict alternation of silicate sheets and organic interlayer cations.

Hectorite is prepared by a melt synthesis followed by a long-term annealing step to homogenize the distribution of $Li^+$ in the layers yielding a uniform layer charge. Only after annealing, Na-Hc delaminates as received in water.[22] Non-annealed Hectorite (HcNA) shows a less uniform distribution of $Li^+$ in the octahedral sheet, leading to domains with higher and lower layer charge, the latter blocking delamination.[22] Thus, HcNA requires a gentle cation exchange to the large and hydrophilic aminosugar megluminium ($Meg^+$) to achieve delamination.[29] Il and Ke are prepared in their sodium form via hydrothermal routes. Both possess a higher layer charge (3.7 $e/nm^2$ compared to 2 $e/nm^2$ of Hc), hindering delamination due to stronger Coulombic interactions. Here, intercalation of $Meg^+$ can also overcome these attractive forces and enable delamination.[30, 31] To allow comparison, annealed Hc was also transferred to its $Meg^+$ form. Repeated washing lowers the ionic strength and yields nanosheets for all three silicates by spontaneous 1D dissolution.[29-31] The diameter of MegHc nanosheets was additionally reduced by ultrasonic treatment to adjust the size differences between the materials (Fig. S2A). With these three model silicates at hand, structural effects on anisotropic thermal transport can be systematically studied, such as the $Li^+$ distribution in the OL, layer thickness, or H-bonds formed between the interlayer cation to the basal surfaces.

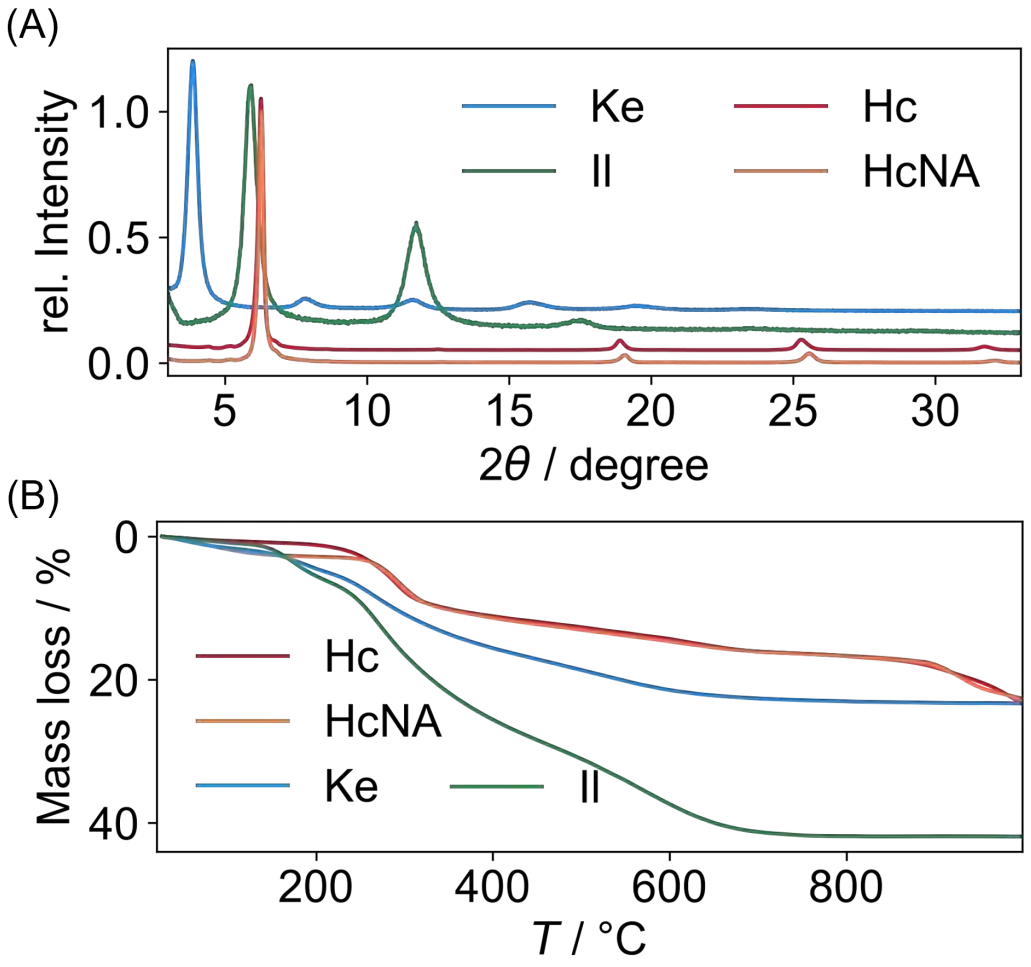

Figure 2: (A) XRD of turbostratically restacked, free-standing megluminium-silicate Bragg stacks; (B) TGA curves for these silicates.

Due to their large aspect ratios (600 to 8000), nanosheets are rotationally locked in a coplanar arrangement and form nematic liquid crystals even at low concentrations (Fig. S2B). Spray coating of such dilute nematic suspensions onto flat substrates forces the nanosheets to arrange coplanar to the substrate and form monodomain Bragg stacks. A Bragg stack can be viewed as a macroscopic 1D crystal with periodic stacking of inorganic nanosheets and organic intercalant, but without interplane order (turbostratic). X-ray diffraction (XRD, Fig. 2A) reveals ordered stacking of the nanosheets as indictated by rational series of $00l$ reflections for all films. Due to the good texture recorded in reflection mode, in-plane $hk$ reflections are absent. Both MegHc films show good 1D crystalline order with sharp reflections up to the 005 reflection corresponding to a $d$-spacing of 14.1 Å and 14.0 Å, respectively. Reflections for MegIl and MegKe are broader but still reach out to the 004 or 006 reflections with $d$-spacings of 15.1 Å and 22.7 Å, respectively. Cross-sectional transmission electron microscopy (TEM, Fig. S2C) confirms the monodomain periodic stacking in these films. From the $d$-spacings and the crystallographic layer thickness, the gallery height and nanosheet volume fraction $\phi_{\text{sheet}}$ are calculated (Table 1). Additionally, layer charge, surface bonds, and interface density in the stacking direction ($2/d$) are given.

Due to the increased layer charge for Il and Ke compared to Hc, more $Meg^+$ is intercalated, and the gallery height is higher. Based on the weight loss from thermogravimetric analysis (TGA, Fig. 2B) and the absence of $Na^+$ in energy dispersive X-ray spectroscopy (EDX, Fig. S1C), chemical formulas can be stated as $Meg_{0.5}[Mg_{2.5}Li_{0.5}Si_4O_{10}F_2]$ for both MegHc and MegHcNA, $Meg_{0.8}[Si_4O_{7.8}(OH)_{1.2}]$ for MegIl, and $Meg_{0.8}[Si_{10}O_{19.8}(OH)_{1.2}]$ for MegKe. Partial protonation of the basal siloxane groups of Il and Ke upon cation exchange lowers the layer charge and leads to a decreased amount of $Meg^+$ in the interlayer.

Table 1: Structural data for the megluminium-silicate Bragg stacks.

| Bragg stack | MegHc | MegHcNA | MegIl | MegKe |
| --- | --- | --- | --- | --- |
| ***d*-spacing** / Å | 14.1 | 14.0 | 15.1 | 22.7 |
| **Gallery height** / Å | 4.5 | 4.4 | 8.0 | 6.8 |
| $\boldsymbol{\phi}_{\mathbf{sheet}}$ / vol% | 68 | 69 | 47 | 70 |
| **Interface density** / $nm^{-1}$ | 1.42 | 1.43 | 1.32 | 0.88 |
| **Layer charge** / e $nm^{-2}$ | 2 | 2 | 3 | 3 |
| **Basal functional groups** | Si-O-Si | Si-O-Si | $Si\text{-}O^-$, Si-OH | $Si\text{-}O^-$, Si-OH |

Fourier transform infrared spectra (FTIR, Fig. S3A) show only subtle changes after $Meg^+$ intercalation. All Na-silicates show defined OH stretching vibrations at 3630 to 3660 $cm^{-1}$, as well as broader bands down to 3000 $cm^{-1}$ attributed to interlayer water coordinated to interlayer cations. The well resolved band at 1630 $cm^{-1}$ corresponds to the bending mode of this water. Signals from the silicate sheets appear below 1250 $cm^{-1}$. Ilerite shows one characteristic Si-O-Si vibration at 1210 $cm^{-1}$, while Kenyaite shows multiple vibrations in this area due to its more convoluted layer structure.[32] For Hc, signals from the silicate network appear as a broad band around 950 $cm^{-1}$.[23] Il and Ke show a strong absorption at 1050 $cm^{-1}$ from $Si\text{-}O^-$. Megluminium intercalation leads to a broadening and redshift in the O-H stretching domain of the spectra. Although MegCl shows multiple defined bands in this region, they are not apparent in the intercalated films, suggesting a disordered network of H-bonds in the interlayer space for all films.[33, 34] Water was almost fully removed, and small bands at 1470 $cm^{-1}$ from C-H bending confirm the intercalation of the organic molecule.[35] Silica signals are broadened due to underlying C-O vibrations from the aminosugar. One additional signal at 940 $cm^{-1}$ appears for MegIl and MegKe, which likely stems from Si-O-H bonds,[36-38] suggesting a modulation of bonding to basal surfaces, potentially due to hydrogen bonding to the interlayer cation. Raman spectra (Fig. S3B) further confirm these results, revealing disordered OH vibrations and strong signals from organic C-H vibrations in the intercalates (2970 $cm^{-1}$ and 1455 $cm^{-1}$).

## 2.2 Thermal Anisotropy

The Bragg stacks under consideration exhibit significantly higher thermal conductivities in the plane of the nanosheets than along the stacking direction (Fig. 3). However, despite the structural similarity and the use of the same interlayer cation for all materials, the anisotropies differ significantly, ranging from 2.7 ± 0.6 for MegIl to 20.6 ± 1.5 for MegHc. The thermal conductivities of MegHc fall within the range of other charged 2:1 layered silicates that exhibit up to 4 $Wm^{-1}K^{-1}$ in-plane and 0.5 $Wm^{-1}K^{-1}$ cross-plane.[39-42] For MegIl and MegKe, the in-plane thermal conducitvity $k_{\parallel}$ is substantially lower with 0.9 and 1.2 $Wm^{-1}K^{-1}$, respectively. The values are more in line with other layered silicates lacking an OL, or framework silicates.[39] This clearly demonstrates that the layered nanostructure alone is not sufficient to obtain high thermal anisotropies.

Given the large lateral size of the nanosheets (> 1 µm), we rule out that boundaries between adjacent sheets play a significant role in reducing the in-plane thermal conductivity. Previous work has found no change in the thermal conductivity of Hectorite upon decreasing the nanosheet diameters even down to few 100 nm.[23] In crystalline materials, a higher amount of point defects generally lowers the thermal conductivity.[43] To test whether this could be a major contribution to the higher anisotropy of Hectorite, we compare MegHc with MegHcNA, which exhibits an inhomogeneous distribution of $Li^{+}$ and $Mg^{2+}$ and, therefore, additional phonon scattering at point defects. Indeed, we observe an 18% reduction of $k_{\parallel}$, while the cross-plane conductivity $k_{\perp}$ remains unchanged. Since this reduction is comparatively small, we conclude that phonon scattering at point defects plays only a minor role in the observed anisotropy trends. To further elucidate the origin of the different anisotropies, we complement the thermal characterization with measurements of the acoustic phonon velocity by Brillouin light scattering (BLS).

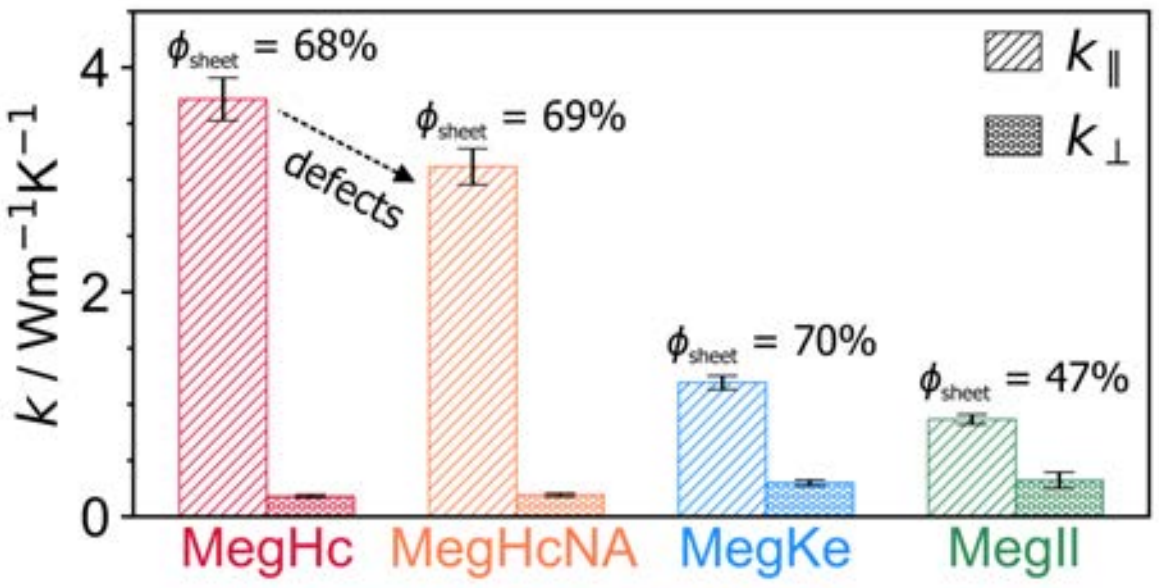

Figure 3: Thermal anisotropy of Hectorite (MegHc and MegHcNA), Kenyaite (MegKe), and Ilerite (MegIl) Bragg stacks with megluminium as the interlayer cation. $k_{\parallel}$: in-plane conductivity along the nanosheets. $k_{\perp}$: cross-plane conductivity across the nanosheet stack.

## 2.3 Acoustic Anisotropy

Within the Debye-Callaway framework,[44] [45] low-frequency phonons can contribute significantly to thermal transport in solids. Anisotropic materials like Bragg stacks exhibit directional variations of the phonon velocities that can affect the thermal anisotropy. To investigate this relationship, we employed angle-resolved Brillouin light scattering (BLS) spectroscopy to map acoustic phonon phase velocities as a function of propagation direction, from the out-of-plane stacking axis to the transversely isotropic film plane.

As a representative example, we consider the BLS results obtained from a MegHc film. Figures 4A and 4B show the BLS spectra obtained at selected incident angles in the backscattering (BS) configuration without and with a mirror substrate, respectively.

The quasi-longitudinal (QL) and quasi-transverse (QT) acoustic modes were detected in the parallel-polarized (VV) configuration, whereas the pure-transverse (PT) modes were observed in the cross-polarized (VH) configuration. At all investigated incident angles $\beta$, the QL appears as the highest-frequency peak in the VV spectra (Fig. 4A). The measured Brillouin frequency shifts $f$ depend on the phonon propagation direction, defined by the angle $\alpha$ between the phonon wavevector $\mathbf{q}$ and the stacking axis [001] (inset to Fig. 4A). In the BS geometry, the phonon wavevector magnitude is given by $q = 4\pi n/\lambda_0$, where $n$ is the relevant refractive index, which may depend on propagation direction and light polarization, and $\lambda_0$ = 532 nm is the wavelength of the probing laser light (section S3.1). The corresponding phase velocity $v$ of the phonons is given by $2\pi f/q$. After accounting for the optical anisotropy, the measured frequency shifts, thus provide the acoustic phase velocities along the stacking axis ($\alpha = 0°$), within the film plane ($\alpha = 90°$), and at intermediate propagation angles ($0° < \alpha < 90°$). Additional BS measurements performed on the film edge provided access to the in-plane phonon propagation ($\beta = \alpha = 90°$, section S3.1). Combined with measurements in other scattering geometries, these results also enabled the determination of the in-plane and out-of-plane refractive indices $n_{\parallel} = n_1$ and $n_{\perp} = n_3$, respectively (Table S2).

Additionally, the BS spectra recorded with a mirror substrate reveal acoustic modes propagating within the film plane ($\alpha = 90°$). Here, the reflection of the incident beam from the mirror produces an artificial-transmission (a-T) scattering geometry (inset to Fig. 4B), and the probed phonon wavevector magnitude is given by $q = 4\pi \sin(\beta)/\lambda_0$. Thus, varying $\beta$ changes the phonon wavevector magnitude while maintaining the same in-plane propagation direction. In this geometry, the VV spectra show a relatively broad peak corresponding to the QL mode, whereas the PT mode is observed in the VH spectra. The a-T spectra therefore allow the in-plane QL and PT phase velocities to be determined independently of the refractive index. Independent measurements in the 90A scattering geometry further confirmed these velocities, showing agreement within experimental uncertainty (Fig. S7).

The complete set of BS measurements yielded the angular dependence of the acoustic velocities, presented in Figure 4C-E. The solid lines represent the velocities calculated with the Christoffel equations, where the elastic stiffness coefficients were fitted to the experimental data (symbols) (section S3.2, table S2).

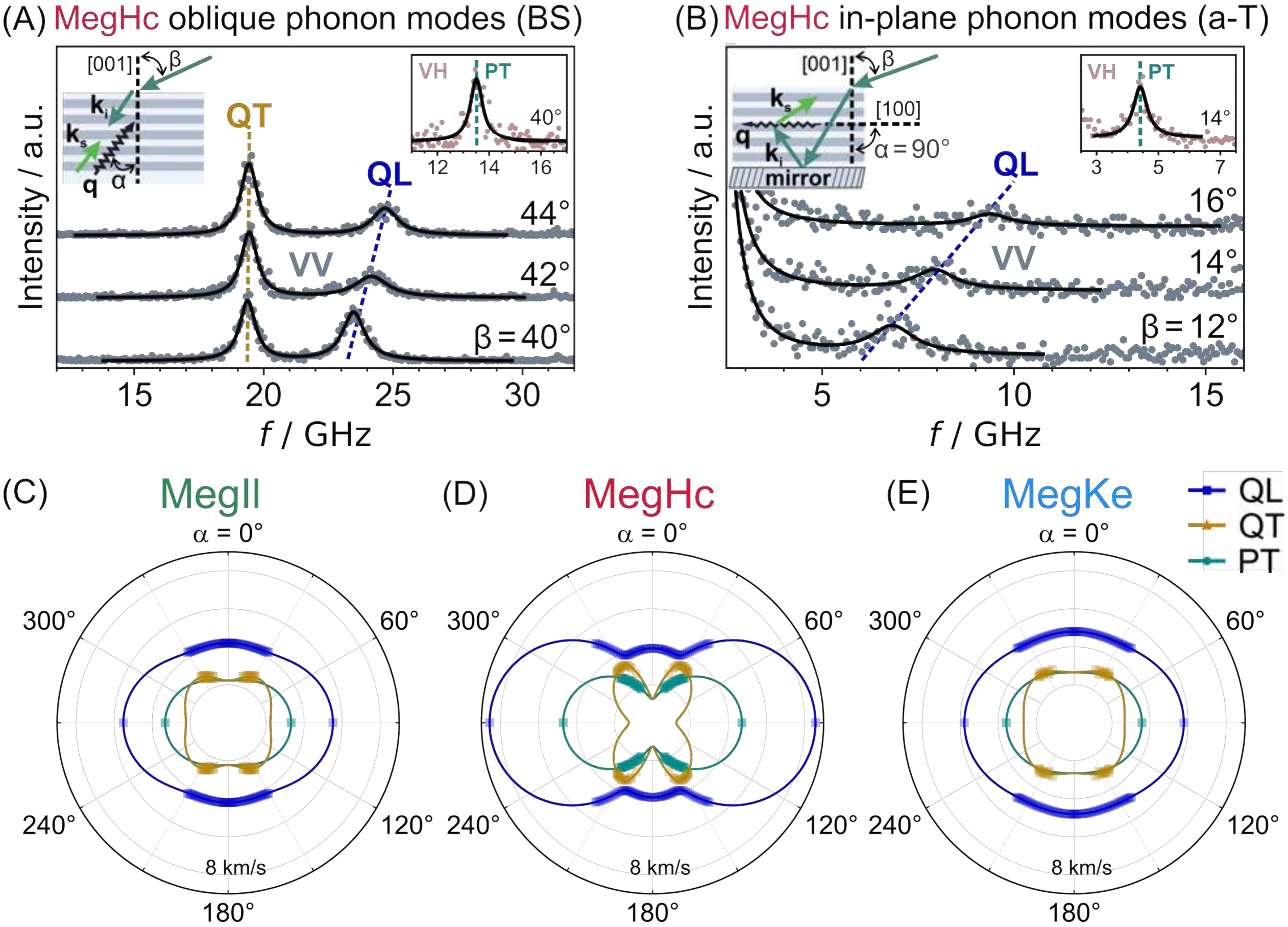

Figure 4: BLS measurements illustrating the pronounced acoustic anisotropy of Meg-based Bragg stacks. (A, B) Polarized BLS spectra (normalized and averaged over Stokes and anti-Stokes region) of the MegHc film. (A) Backscattering geometry. $\mathbf{q}$ is at an angle $\alpha$ to the film normal (top-left inset). (B) Artificial transmission peaks arising from internal reflection of the incident light from a mirror substrate in the backscattering measurement geometry. Here, $\mathbf{q}$ lies in the film plane ($\alpha = 90°$; top-left inset). $\mathbf{k_i}$ and $\mathbf{k_s}$ are the wave vectors of the incident and scattered light, and $\beta$ is the incident angle of the laser beam. The top-right insets show the weaker depolarized (VH) peak corresponding to the PT mode. (C-E) Polar plot representation for the angular dispersion of QL, QT and PT mode velocities $v(\alpha)$ obtained experimentally (markers) and from calculation (lines) for MegIl, MegHc and MegKe. The experimental velocities are also plotted at the angular positions that are equivalent to the measured $\alpha$ due to the symmetry of the Bragg stacks.

Examining the experimental and calculated phase velocities $v$ of MegHc and the other films reveals their evident anisotropy in terms of in-plane ($\alpha = 90°$) and cross-plane ($\alpha = 0°$) acoustic phonon modes (Table 2). This anisotropy is also reflected in the elastic and mechanical properties derived from the velocities (Table S3, S4). Especially $v_{QL}^{\parallel}$ and $v_{PT}^{\parallel}$ are clearly correlated with the in-plane thermal conductivity, indicating that higher stiffness in the nanosheet plane is related to an increased conductivity. Like for the thermal anisotropy, the directional changes in velocity are particularly pronounced for MegHc, which exhibits exceptionally high longitudinal in-plane stiffness $C_{11} \propto (v_{QL}^{\parallel})^2$, paired with a low shear stiffness $C_{44} \propto (v_{T}^{\perp})^2$. The connection between acoustic and thermal properties is discussed in more detail in section 3.2.

Table 2: In-plane ($k_{\parallel}$) and cross-plane ($k_{\perp}$) thermal conductivity and acoustic phonon velocities $v$ of the Bragg stack materials. $v$ is given for the quasi-longitudinal (QL) and pure-transverse (PT) modes at $\alpha = 90°$ ($v^{\parallel}$) and $\alpha = 0°$ ($v^{\perp}$). For symmetry reasons, the quasi-transverse (QT) modes obey $v_{\mathrm{QT}}^{\perp} = v_{\mathrm{QT}}^{\parallel} = v_{\mathrm{PT}}^{\perp}$. Therefore, we denote the cross-plane transverse velocity as $v_{\mathrm{T}}^{\perp}$.

| **Bragg stack** | $\boldsymbol{k_{\parallel}}$ ($Wm^{-1}K^{-1}$) | $\boldsymbol{k_{\perp}}$ ($Wm^{-1}K^{-1}$) | $\boldsymbol{k_{\parallel}/k_{\perp}}$ | $\boldsymbol{v_{QL}^{\parallel}}$ (km/s) | $\boldsymbol{v_{PT}^{\parallel}}$ (km/s) | $\boldsymbol{v_{QL}^{\perp}}$ (km/s) | $\boldsymbol{v_{T}^{\perp} = v_{QT}^{\parallel}}$ (km/s) |
|---|---|---|---|---|---|---|---|
| **MegHc** | 3.72 ± 0.19 | 0.18 ± 0.02 | 20.6 ± 1.5 | 8.60 ± 0.17 | 4.70 ± 0.09 | 3.92 ± 0.08 | 1.19 ± 0.02 |
| **MegKe** | 1.19 ± 0.06 | 0.30 ± 0.03 | 3.97 ± 0.28 | 5.77 ± 0.11 | 3.56 ± 0.07 | 4.81 ± 0.09 | 2.64 ± 0.04 |
| **MegIl** | 0.87 ± 0.04 | 0.32 ± 0.07 | 2.68 ± 0.58 | 5.51 ± 0.11 | 3.31 ± 0.06 | 4.19 ± 0.08 | 2.22 ± 0.04 |

# 3. Discussion

## 3.1 Effect of the Interlayer Material

The nature of the interlayer material used in the fabrication of Bragg stacks has an intricate influence on their properties, since it simultaneously affects the volume fraction of nanosheets, the density of interfaces within the material, as well as the type and strength of the interaction between the nanosheet and the interlayer material. All these factors must be considered when discussing the influence of the interlayer cation $Meg^{+}$. $k_{\parallel}$ of all Hc Bragg stack materials that have been studied so far (MegHc, NaHc, and NaHc with different polymers incorporated in the interlayer)[23-25] follow a linear relationship with the nanosheet volume fraction $\phi_{\mathrm{sheet}}$ (Fig. S6), as expected for parallel resistor effective medium behavior (Fig. 5A). We can use this simple model to estimate the in-plane thermal conductivity $k_{\mathrm{sheet}}$ of the pristine Ke and Il-nanosheets, which cannot be measured directly since $Meg^{+}$ is required to enable their spontaneous delamination. This estimation yields $1.63 \pm 0.09\ \mathrm{Wm^{-1}K^{-1}}$ and $1.64 \pm 0.09\ \mathrm{Wm^{-1}K^{-1}}$ for Ke and Il, respectively. Thus, the difference in $k_{\parallel}$ between MegKe and MegIl originates primarily from the different $\phi_{\mathrm{sheet}}$, while the nanosheets themselves exhibit similar conductivities due to their closely related crystal structures. The crystal structure of the Hc nanosheets differs substantially due to the sandwiched OL, and the NaHc nanosheets possess a significantly higher conductivity of $5.71\ \mathrm{Wm^{-1}K^{-1}}$.[24]

Contrasting the in-plane trends, $k_{\perp}$ depends not only on $\phi_{\mathrm{sheet}}$ but also on the chemical nature and density of interfaces within the material. For example, consider a comparison of MegIl and MegHc. Despite the similar interface density and lower $\phi_{\mathrm{sheet}}$ in MegIl, the cross-plane conductivity is 79% higher, indicating that its megluminium-nanosheet interfaces introduce less phonon scattering than in MegHc. To rationalize the contributions to $k_{\perp}$, the series resistor model illustrated in Fig. 5A is employed, which incorporates the effects of volume fraction and interface density. Note that including only the thermal resistances of the nanosheet and megluminium layers is not sufficient to explain the low $k_{\perp}$, especially in the case of Hc, as the interfaces within the material introduce additional thermal resistances $R_{\mathrm{interface}}$ (see Fig. 5B).[24] Consequently, $R_{\mathrm{interface}}$ can serve as a measure of interface-induced deviations from an effective medium behavior. Calculating $R_{\mathrm{interface}}$ requires estimates for the cross-plane conductivities within the nanosheets and within the megluminium interlayer, respectively. To this end, we used the $k_{\mathrm{sheet}}$ conductivities derived from $k_{\parallel}$ and the bulk conductivity of meglumine ($k_{\mathrm{Meg}} = 0.181\ \mathrm{Wm^{-1}K^{-1}}$). This approach neglects potential influences of the nanoscale confinement on the thermal conduction across the megluminium or the nanosheet layers. Nonetheless, it represents a useful approximation that enables comparing the cross-plane conductivity in materials with different $\phi_{sheet}$ and interface densities.

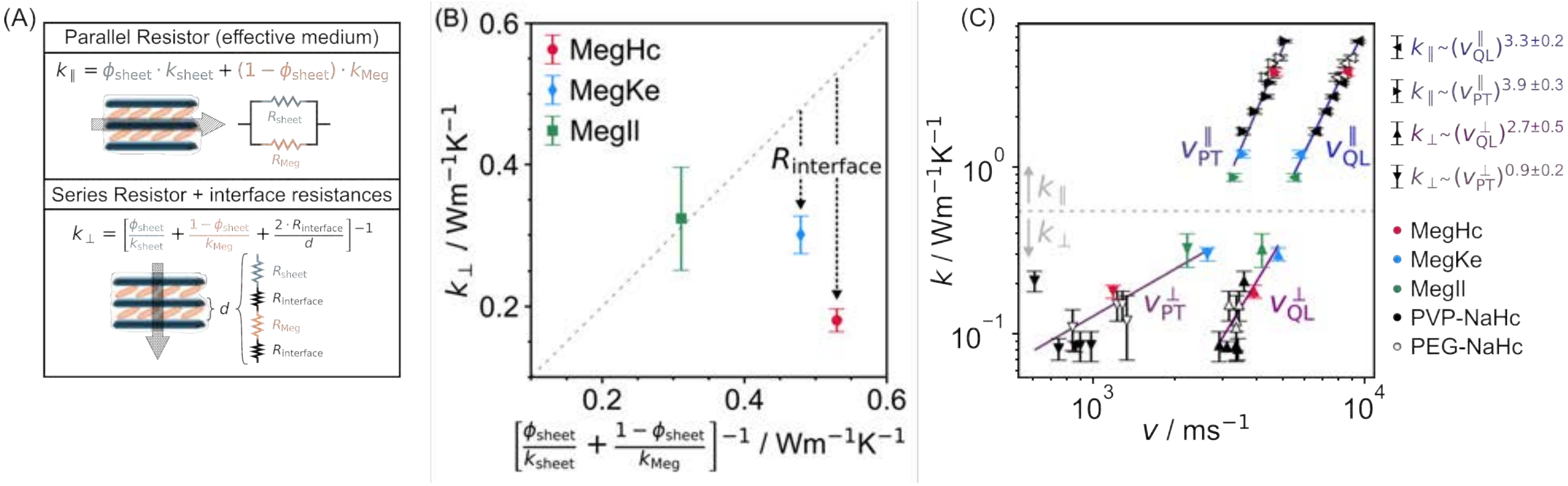

Figure 5: Interpretation of the thermal transport trends. (A) Overview of the parallel and series resistor models used to interpret the in-plane and cross-plane conductivities. (B) Influence of the nanosheet interfaces on $k_\perp$. (C) Correlation of the directional thermal conductivities and BLS velocities of Meg-based Bragg stacks (colored symbols) and Hectorite hybrid Bragg stacks with polyvinylpyrrolidone (PVP-NaHc, filled black symbols, Wang *et al.*[24]) and polyethylene glycol (PEG-NaHc, open symbols, Dörres *et al.*[25]). Solid lines represent power law fits ($k = a \cdot v^b$) fit to the respective data sets. The trend of $k_\parallel$ with respect to $v_{QT}^{\parallel}$ is not shown since there was no apparent correlation.

The series resistor model yields $R_{\text{interface}}^{\text{MegHc}} = (2.6 \pm 0.4) \cdot 10^{-9}\ m^2KW^{-1}$, $R_{\text{interface}}^{\text{MegKe}} = (1.4 \pm 0.3) \cdot 10^{-9}\ m^2KW^{-1}$ and $R_{\text{interface}}^{\text{MegIl}} = (-0.1 \pm 0.5) \cdot 10^{-9}\ m^2KW^{-1}$, showing that the thermal resistance caused by the internal interfaces is lower in the case of MegKe and MegIl. In contrast to Hc, the nanosheet basal surfaces of Ke and Il are more corrugated and exhibit terminal siloxane and silanol groups, so the enhanced interaction could be due to structural differences in the intercalated megluminium or the strength of hydrogen bonding. Considering our interface density definition ($2/d$), Wang *et al.*[24] previously reported interfacial resistances of $(2.3 \pm 0.3) \cdot 10^{-9}\ m^2KW^{-1}$ for Hectorite with $Na^+$ interlayer cations (NaHc) and $(11.2 \pm 1.0) \cdot 10^{-9}\ m^2KW^{-1}$ for NaHc with polyinylpyrrolidone (PVP) added in the interlayer. Therefore, although megluminium is an organic cation, it does not increase interfacial resistance as strongly as introducing polymer into the interlayer does. We attribute this to the various H-bonding acceptors and donors that facilitate stronger interactions across the soft/hard interface.

## 3.2 Effect of the Nanosheet Crystal Structure

In addition to its effect on the interfacial resistance, the nanosheet crystal structure also influences the phonon transport within the sheets, which is particularly relevant for the in-plane conductivity. As inferred earlier via a parallel resistor effective medium consideration, the thermal conductivity along pristine Hc nanosheets is a factor of 3.5 higher than for the Ke and Il nanosheets. This represents the most pronounced difference between the studied nanosheet materials and is the largest contributor to the observed thermal anisotropy trend.

Since we established earlier that the lateral nanosheet dimensions are large and point defects are of minor relevance at room temperature, we attribute the higher conductivity within the Hc sheets to a more rigid silicate network that facilitates phonon transport. In this context, the acoustic phonon velocities are relevant, since they are linked to the elastic stiffness tensor. We observe a pronounced correlation of the $v_{QL}^{\parallel}$ and $v_{PT}^{\parallel}$ velocities with the in-plane conductivity $k_{\parallel}$ across several studies of Bragg stack materials[24, 25] (Fig. 5C), corroborating the important role of the nanosheet rigidity for the in-plane conduction.

The acoustic velocity is known to be an important factor when describing the thermal conductivity in solids within the Debye-Callaway framework.[44] [45] If phonon scattering is dominated by Umklapp processes, common models invoke a correlation of thermal conductivity and sound velocity according to $k \propto \bar{v}^3$, whereas boundary-dominated scattering yields $k \propto \bar{v}$.[45] Here, $\bar{v}$ represents a velocity average that weights the contributions of longitudinal and transverse modes consistent with the applied model.[46] However, for strongly anisotropic layered materials, such models have limited applicability, since directional thermal transport depends on anisotropic phonon dispersion relations, the projections of phonon group velocities along the heat-transport direction, and phonon relaxation times.[47, 48]

Despite the complexity of our collection of layered materials and the concomitant lack of a straightforward theoretical description based on the measured velocities, the correlation of the conductivity with these velocities (Fig. 5C) can provide valuable insights into the phonon scattering mechanisms at play in the respective direction inside the material. We quantified each of the correlations by fitting a power law ($k = a \cdot v^b$), yielding a scaling factor $b$ for each velocity. Only for $v_{QT}^{\parallel}$ (which, for symmetry reasons, is equivalent to $v_{QT}^{\perp}$ and $v_{PT}^{\perp}$), no meaningful correlation with $k_{\parallel}$ was found. In the in-plane direction, the correlations strictly obey a scaling between $b = 3$ and $b = 4$. This indicates predominantly Umklapp-limited phonon transport and suggests that nanostructuring has no pronounced effect on the in-plane conductivity, consistent with the parallel resistor effective medium behavior reported for Hectorite Bragg stacks.[24, 25] In contrast, the cross-plane correlations are less distinct and exhibit scalings with $b < 3$, consistent with additional scattering introduced by the interfaces within the Bragg stack nanostructure. Depending on the specific Bragg stack under consideration, the interactions at the interfaces within the material change, which is expected to affect the strength of the phonon scattering. Therefore, we attribute the higher spread in the cross-plane correlations to variations of the nature of the internal interfaces.

# 4. Conclusion

Three monodomain Bragg stack films were fabricated from silicate nanosheets with distinct structures but otherwise very similar properties. Their thermal and acoustic properties were studied to deepen our understanding of the intricate interplay of factors that govern thermal anisotropy in Bragg stacks. Our findings enable a more targeted design of Bragg stack materials to harness their remarkable thermal anisotropy, which ranged from $2.7 \pm 0.6$ to $20.6 \pm 1.5$ in the present study. Based on the strong correlation between in-plane conductivities and acoustic phonon velocities, we identified the stiffness of the silicate layer as the main factor enabling high in-plane conductivity and thus high anisotropy, whereas point defects and grain boundaries only play a minor role. Nanosheets with high intrinsic thermal conductivity are therefore crucial for fabricating high thermal anisotropy Bragg stacks. Acoustic phonon velocity measurements support that in-plane conductivity is governed by Umklapp scattering, whereas in the cross-plane direction, interfaces within the Bragg stack material introduce additional scattering.

These interfaces are crucial for suppressing the cross-plane conductivity, since they introduce additional thermal resistances. Employing a series resistor model allowed us to rationalize several contributions to cross-plane conductivity and estimate this additional interfacial thermal resistance contribution. The interfacial resistances in the Hectorite-based Bragg stacks with relatively inert basal planes facing the interlayer are significantly higher than in the softer hydrous layer silicates Ilerite and Kenyaite, which are capable of forming hydrogen bonds with interlayer moieties at the interface. Our findings thus highlight the importance of combining intrinsically conductive nanosheets with weakly interacting nanosheet-interlayer interfaces that strongly impede cross-plane heat transport to maximize thermal anisotropy in Bragg stack materials.

# 5. Associated Content

## Supporting Information

Detailed experimental methods for synthesis, delamination, and film preparation. Additional analysis of powders (XRD, SEM), nanosheets (EDX, SLS, SAXS), and films (TEM, FTIR). Description of thermal metrology and analysis (pycnometry, DSC, MTPS, LIT and PA measurements). Overview of thermal results and additional comparison to literature. Description of BLS experiments, calculations, and results with mechanical moduli and BLS heat maps.

# 6. Acknowledgements

The authors acknowledge Marco Schwarzmann for sample preparation and measuring SEM, EDX, and TEM. The authors gratefully acknowledge the support and funding by the German Research Foundation (DFG) within CRC 1585 (project number 492723217) for projects C01, B03, and C02. DK and BG acknowledge the financial support from the National Science Centre, Poland, under the SONATA BIS grant no. UMO-2024/54/E/ST3/00232. Support from the keylabs (Mesoscale Characterization: Scattering Techniques and Electron and Optical Microscopy) of the Bavarian Polymer Institute (BPI) at the University Bayreuth is greatly appreciated. The use of DFG INST91/443-1 (438562776) is acknowledged. Perplexity has been used for language polishing.

# Supporting Information

## Thermomechanical Anisotropy in Megluminium-Silicate Hybrid Bragg Stacks

Simon Freund[1], Ingmar Pietsch[1], Durgesh Karajgaonkar[2], Daniel Friedrich[1], Sabine Rosenfeldt[1,3], Eva M. Herzig[4], Bartlomiej Graczykowski[2]*, Josef Breu[1,3,5,6]*, Markus Retsch[1,3,5,6,7]*

1 Faculty of Biology, Chemistry & Earth sciences, University of Bayreuth, Universitätsstraße 30, Bayreuth, 95447, Germany

2 Faculty of Physics and Astronomy, Adam Mickiewicz University, Uniwersytetu Poznanskiego 2, Poznan 61-614, Poland

3 Bavarian Polymer Institute (BPI), University of Bayreuth, Universitätsstraße 30, Bayreuth, 95447, Germany

4 Dynamics and Structure Formation – Herzig Group, University of Bayreuth, Bayreuth, 95447, Germany

5 Bavarian Center for Battery Technology (BayBatt), Bayreuth, 95448, Germany

6 Bayreuth Centre for Colloids and Interfaces (BZKG), University of Bayreuth, Universitätsstraße 30, Bayreuth, 95447, Germany

7 Bayreuth Institute for Macromolecular Research (BIMF), University of Bayreuth, Universitätsstraße 30, Bayreuth, 95447, Germany

# S1 Materials and Synthesis

All chemicals were of analytical grade and used without further purification. Hectorite was prepared following an established protocol from a melt in a gas-tight molybdenum crucible (HcNA) and additionally annealed at 1045 °C for 6 weeks (Hc). Ilerite and Kenyaite were synthesized under hydrothermal conditions from sols of the composition $NaOH/SiO_2/H_2O$ 2/4/36 at 100 °C for 21 d for Ilerite and 2/4/35 at 150 °C for 5 d for Kenyaite and both were washed with double distilled water until pH 9. 0.5 g of the silicates were then shaken in 30 mL of a 1 M solution of Meglumine in water, titrated to pH 7 for Hectorite and pH 9 for the other two silicates. The solutions were replaced every 8/16 h via centrifugation for a total of 5 exchanges. Washing these intercalates with water triggered delamination and clear viscous suspension of nanosheets were received. For MegKe and MegHcNA, a nondelaminated fraction had to be removed via centrifugation at 5000 rpm for 10 min. All nanosheet suspensions were concentrated at 23000 g for 30 min and their solid weight content determined by drying small aliquots at 100 °C over night.

For spray coating, the suspensions were diluted to 0.5 wt%. MegHc was additionally subjected to an ultrasonic treatment with an ultrasonic horn at 25 % amplitude for 10 min in an ice bath to reduce its large aspect ratio, slowing the drying process. A fully automatic spray coating device was used to continuously coat substrates with suspensions. After every coating step the wet films were dried at 40 °C for 90 s. For thin films, 100 cycles were coated on cleaned and plasma-treated glass slides, while 700 cycles on freshly corona treated PET-foil (36 µm, Bleher) were employed for free-standing films, which could be peeled off from the substrates by making a small incision through the coating and bending the flexible PET-foil. The films were dried slowly over multiple days, going from 60 to 100 °C and finally under vacuum (10 mbar) for 3 d, after which no changes in the d-spacing could be observed. Afterwards the films were stored in a desiccator over silica gel. Parts of the films were ground in agate mortars and dried again at 100 °C under vacuum for additional experiments.

Powders were packed in 0.5 mm capillaries (Hilgenberg) and X-ray diffractograms (XRDs) were measured on a STOE Stadi P with Cu $K_{\alpha1}$ radiation. A Panalytical Empyrean (Cu $K_{\alpha1}$ and $K_{\alpha2}$) in Bragg-Brentano geometry was used to measure films. Thermogravimetric analyses (TGA) were performed on a Linseis STA PT 1600 at 10 °C/min up to 1000 °C under synthetic air. Scanning electron micrographs (SEM) were captured on Zeiss Ultra plus and energy dispersive X-ray (EDX) spectra were measured on a Zeiss Leo 1530. Cross sections of the films were prepared with a JEOL EM-09100IS Cryo Ion Slicer and transmission electron microscope (TEM) images recorded on a JEOL-JEM-2200FS. For static light scattering (SLS), a Horiba LA-950 was employed, assuming a refractive index of 1.59 for the silicates. For small angle X-ray scattering (SAXS), suspensions were concentrated via centrifugation, filled into 1 mm capillaries and sealed with epoxy resin, water was used as background. A Xenocs Xeuss 3.0 with GeniX 3D Cu High Flux Very Long Focus source with a Dectris Eiger2 R 1M detector was used to measure scattering intensities. 1D data were generated with the software of the instrument (XSACT). One sample (MegHc) was measured at a SAXSLAB/Xenocs Double Ganesha AIR with a Rigaku MicroMax 007HF rotating copper anode and a Dectris Pilatus 300 K position sensitive detector. Scattering intensities were circularly averaged and normalized to the incident beam and measurement time by the instrument software. Fourier transformed infrared spectra (FTIR) were measured on a Bruker IFS66v in total reflection at a resolution of 2 $cm^{-1}$ averaged over 64 scans, while for Raman, a Horiba

XploRA-PLUS confocal Raman microscope with a 532 nm laser and a 600 gr/mm grating was employed, summing over ten 1 s scans.

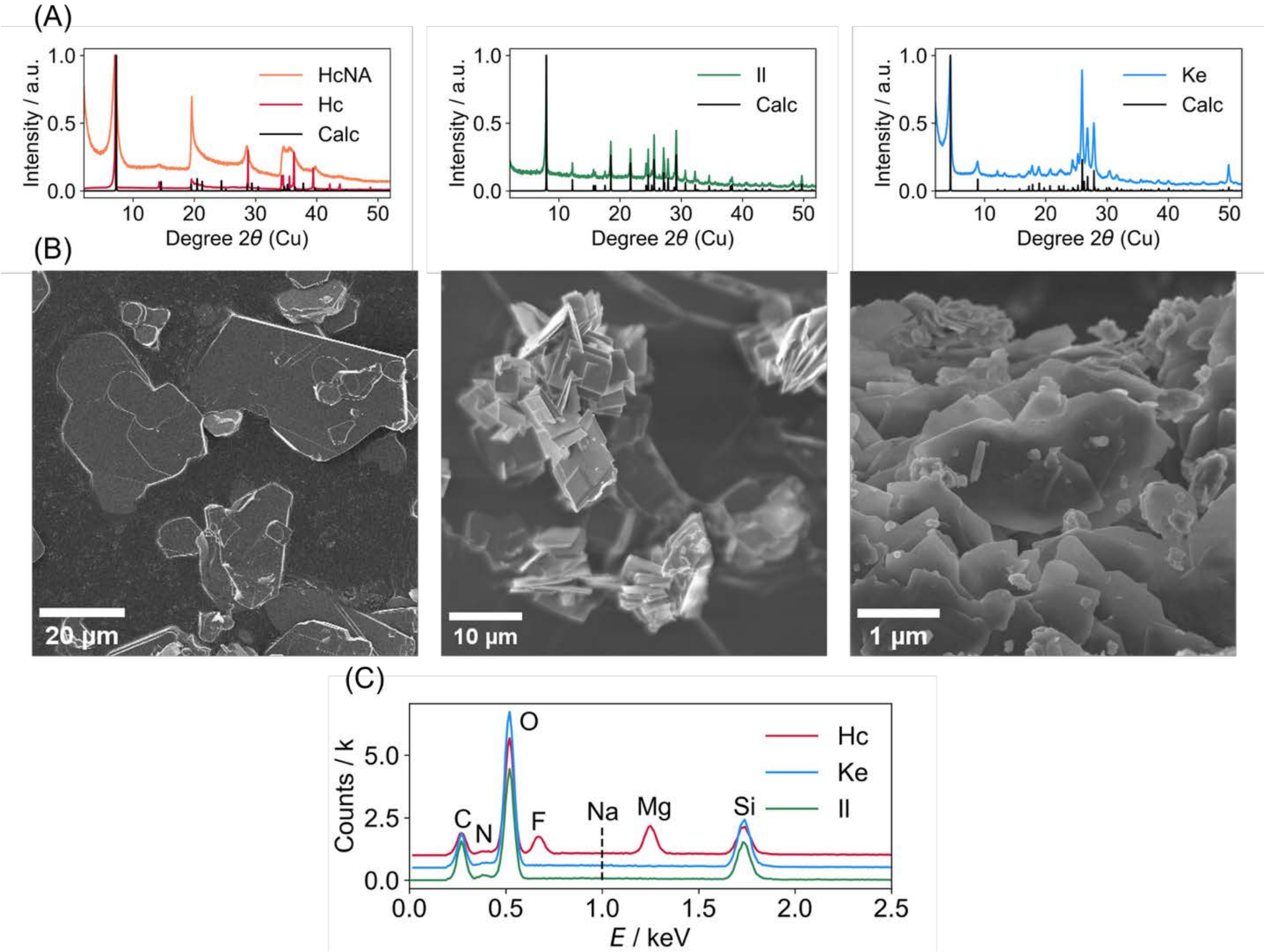

Fig S1: (A) Powder XRDs of the synthesized sodium silicates with calculated patterns from published structures;[1-3] (B) SEM images of the three sodium silicates, showing platy crystallites of varying sizes; (C) EDX spectra of the Meg-silicates, revealing complete removal of Na.

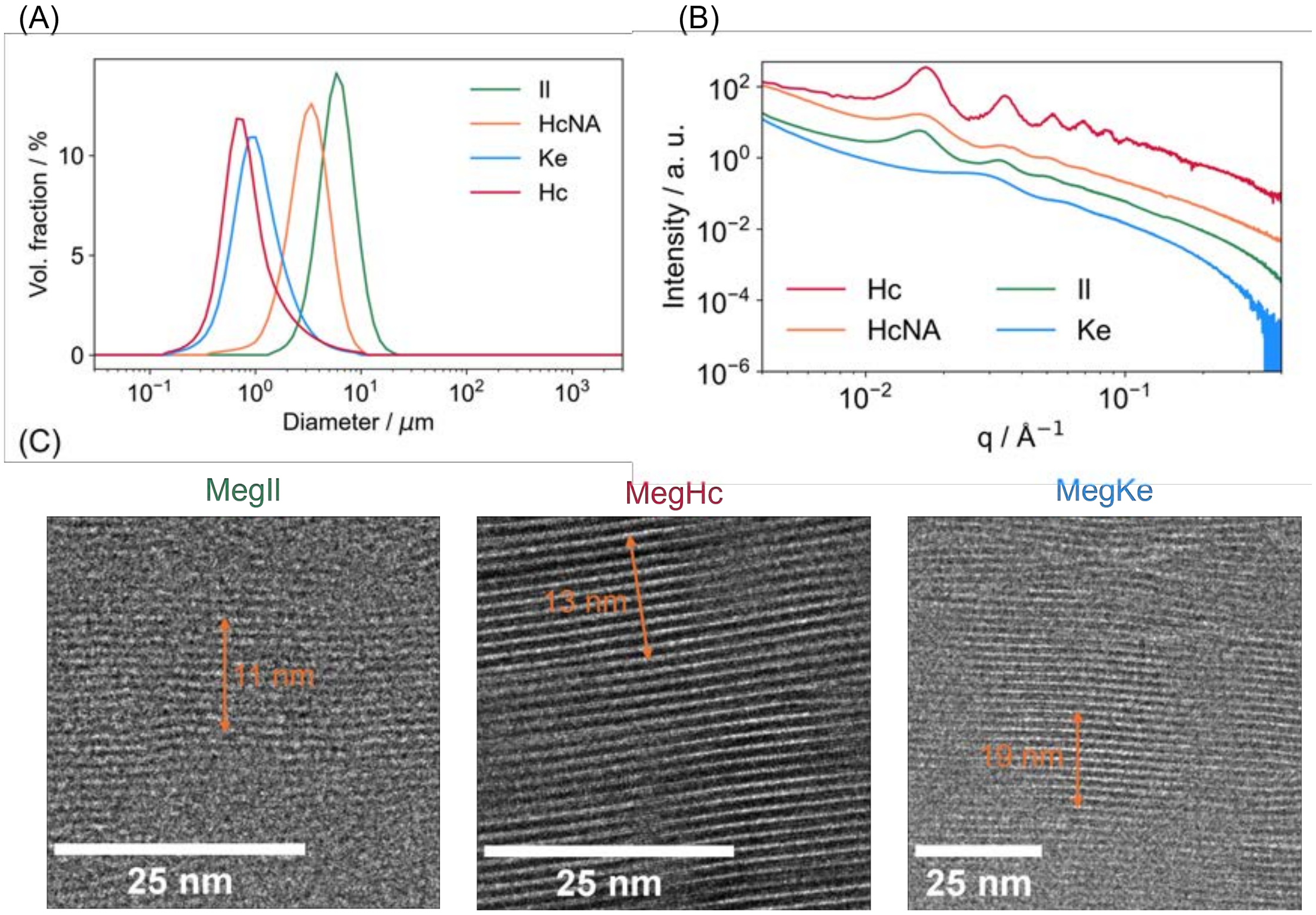

Fig S2: (A) Hydrodynamic size distribution of the Meg-nanosheets determined by SLS; (B) SAXS intensities of nematic suspensions of the nanosheets at solid concentrations of 7.7 wt% for MegHc, 6.1 wt% for MegHcNA, 4.6 wt% for MegIl, and 11.1 wt% for MegKe; (C) Cross-sectional TEM images of the Megluminium films with measured distances over 10 layers revealing a repeating distance of 1.1, 1.3, and 1.9 nm for MegIl, MegHc, and MegKe, respectively.

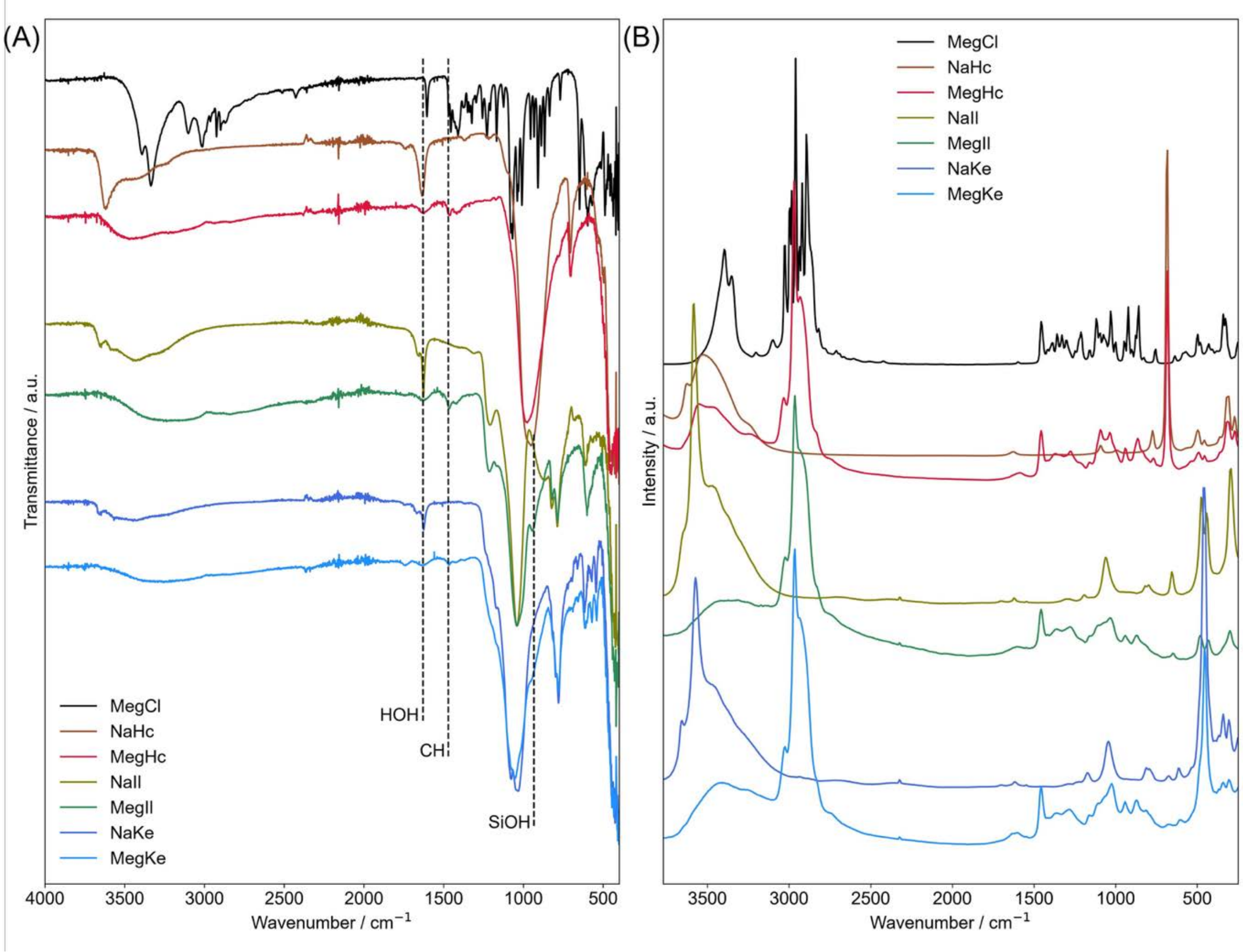

Fig S3: (A) FTIR and (B) Raman spectra of powdered silicates. Characteristic bands marked with dashed lines.

# S2 Thermal Characterization

## S2.1 Helium pycnometry

The density of films ground into a powder was measured with a helium pycnometer Ultrapyc 1200e (Quantachrome Instruments). The powders were weighed with a fine balance into a previously calibrated measurement cell with a nominal free volume of 0.25 $cm^3$. 100 runs were performed to determine the volume and thereby the density of the powders.

## S2.2 Differential scanning calorimetry

The specific heat capacity was determined by DSC measurements of the same ground films according to the ASTM E1269 standard. The measurements were performed on a Discovery DSC 2500 (TA Instruments). The temperature profile ranged from -20 to 120 °C with a heating rate of 20 K $min^{-1}$ and a nitrogen flow of 50 mL $min^{-1}$. The specific heat capacity at 25 °C was used for all calculations.

## S2.3 Lock-in infrared thermography

The in-plane thermal diffusivity was measured via lock-in infrared thermography (LIT) of free-standing films coated with a thin (15-20 nm) carbon coating to enhance laser absorption and IR emission. The free-standing films were mechanically stable and sufficiently thin (< 30 µm) such that through-thickness thermalization can be considered instantaneous on the timescale of the measurement. The films were placed in a vacuum chamber ($p < 10^{-2}$ mbar) and illuminated from the back side with an intensity-modulated ($f = 2$ Hz) 532 nm laser beam focused on the sample. The laser power was selected in a range from 450 µW to 2 mW to ensure a maximum temperature rise of few Kelvin at the sample. The laser beam was slightly angled to avoid signal contributions caused by secondary reflections to the sample and frequency sweeps were performed to ensure suitability of the heating frequency. The resulting temperature oscillation was tracked by recording IR images with an ImageIR 9430 research camera (InfraTec, spectral window: 2.0 – 5.5 µm) mounted with an M=1.0X objective. The software IRBIS active online (InfraTec) transformed the temporal series of IR images into the phase and amplitude of the apparent temperature oscillation (Fig. S4). Linear fitting of the radial decay of these quantities yielded the thermal diffusivity. The slope product approach was used to compensate for remaining heat loss contributions.[4]

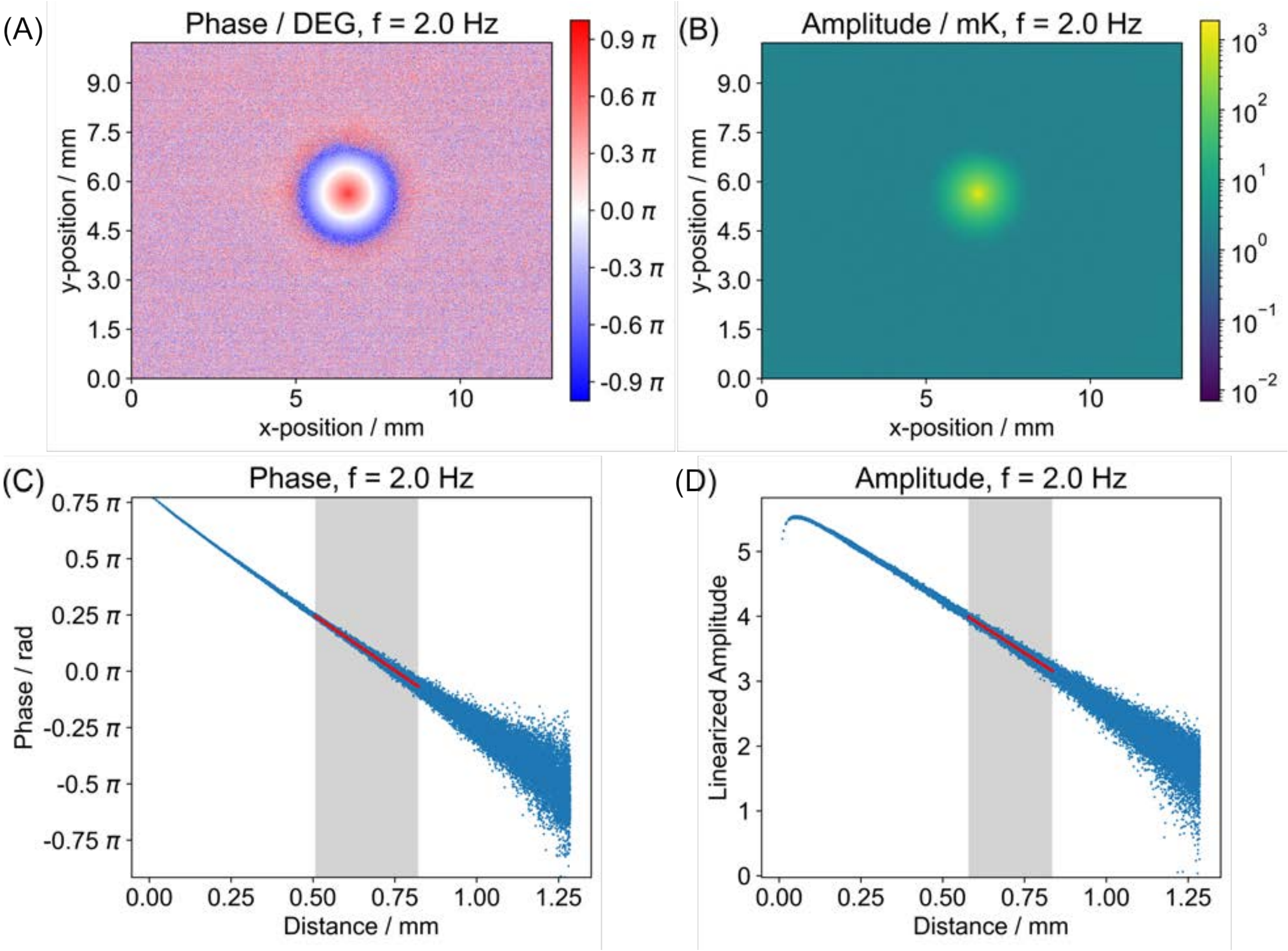

Fig S4: Example LIT measurement and analysis for a MegKe film. (A,B) Spatial distributions of phase and amplitude of the temperature oscillation measured with an IR camera via a lock-in-like detection scheme. (C,D) Linear fits of the radial decay of phase and linearized amplitude, respectively. Both slopes independently yield the thermal diffusivity; their geometric mean is used to compensate for heat loss contributions.

## S2.4 Photoacoustic Method

The cross-plane thermal properties were measured with the photoacoustic method. A 488 nm laser beam was intensity-modulated with a 350-160 electro-optical modulator (ConOptics) to periodically heat at the samples, with frequencies ranging from 310 to 9410 Hz (s. Fig. S5). The sample was mounted to a photoacoustic cell filled with helium at 20 psi. The temperature oscillations in the sample and the He gas create a pressure wave in the gas that was detected with a 4398-A-011 microphone (Brüel & Kjaer) connected to HF2LI lock-in-amplifier (Zurich Instruments). To ensure that heat is deposited only at the sample top, a 100 nm thick Au transducer coating with a 3 nm Cr adhesion layer below was applied to the 1 to 3 µm thick supported (on glass substrates) Bragg stack films. The metal films were prepared by thermal evaporation, and the thickness was monitored with a quartz crystal oscillator.

The thermal properties of the Bragg stack films were extracted according to the procedure described in reference[5]. The phase measured on a clean glass substrate with the same transducer coating as the sample was subtracted from the phase measured at the sample to obtain the thermal phase lag $\Delta\phi$ (s. Fig. S5B). This thermal response was then fitted by a 1D heat flow multilayer model consisting of the He gas, the transducer layer, the sample layer, and the semi-infinite substrate. Therefore, the thermal properties of the known layers are required. The properties of the substrate were $c_p = 866$ $\text{Jkg}^{-1}\text{K}^{-1}$, $D = 0.524$ $\text{mm}^2\text{s}^{-1}$, and $\rho = 2435$ $\text{kgm}^{-3}$, as previously measured using DSC and light flash analysis. For the transducer, literature values $k = 200$ $\text{Wm}^{-1}\text{K}^{-1}$ and $\rho c_p = 2.48$ $\text{MJm}^{-3}\text{K}^{-1}$ were used[6], and the effusivity of helium was $e = 17.4\ Ws^{0.5}m^{-2}K^{-1}$$\text{Ws}^{0.5}\text{m}^{-2}\text{K}^{-1}$.[7] The Bragg stack film thickness was measured with an OLS5000 laser scanning confocal microscope (Olympus) at five areas inside the region used for thermal characterization. Thermal contact resistances between the layers have negligible influence on the thermal response due to the low conductivity of the Bragg stack films. The uncertainties in transducer and Bragg stack film thickness were accounted for in the fitting by a Monte-Carlo approach.[5]

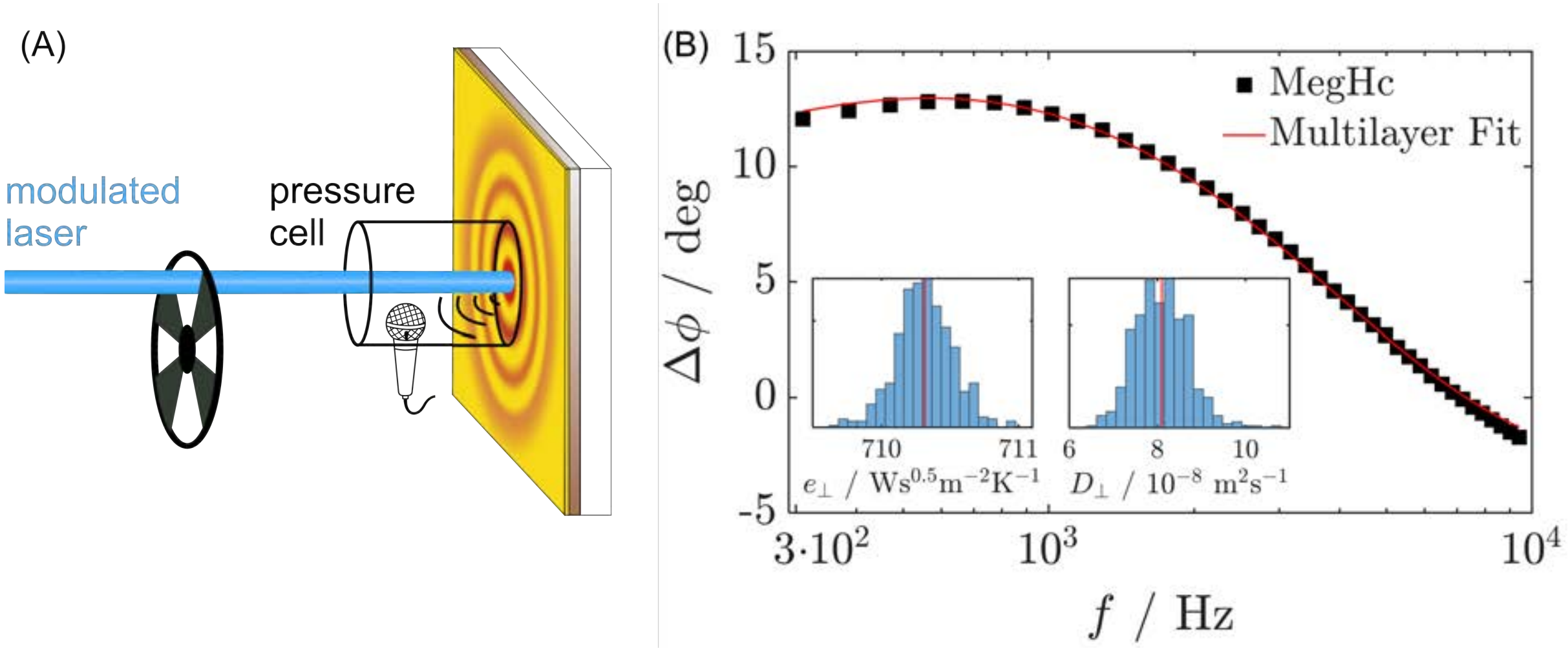


Fig S5: (A) Schematic of the photoacoustic setup used to measure the cross-plane thermal properties. (B) Photoacoustic phase lag of a MegHc sample fitted with the multilayer model described in reference[5]. The insets show histograms of the thermal effusivity and diffusivity obtained in the Monte-Carlo fitting that includes transducer and Bragg stack thickness uncertainties.

## S2.5 Modified Transient Plane Source

The thermal conductivity of a pressed pellet (pellet density $1271$ $kg/m^3$) of pure meglumine was measured using the Modified Transient Plane Source technique (Trident, C-Therm), conforming to the ASTM D7984-16 standard. This method directly yields the thermal diffusivity and conductivity.

## S2.6 Overview of measured thermal properties

The thermal properties obtained for the respective samples are summarized in Tab. S1. From these, the thermal conductivity $k$ can be calculated according to Eq. S1.

$$k = \rho c_p D = e\sqrt{D} \tag{S1}$$

The thermal effusivities $e$ and diffusivities $D$ measured via the photoacoustic method are in reasonable agreement with the measurements of density $\rho$ and specific heat $c_p$, considering the experimental uncertainties of the measurement techniques involved. For the sake of comparison, all conductivities (except for Meglumine) were calculated based on $c_p$ and $\rho$, not via the effusivity.

Table S1: Results of the directly measured thermal quantities of the studied materials.

| Property | MegHc | MegHcNA | MegKe | MegIl | Meglumine |
| --- | --- | --- | --- | --- | --- |
| $\rho \left(\frac{kg}{m^3}\right)$ | 2204 ± 22 | 2277 ± 23 | 2043 ± 20 | 1801 ± 18 | 1271 |
| $c_p \left(\frac{J}{kgK}\right)$ [1] | 1010 ± 51 | 954 ± 48 | 941 ± 47 | 1006 ± 50 | - |
| $D_{\parallel} \left(\frac{mm^2}{s}\right)$ | 1.67 ± 0.01 | 1.40 ± 0.01 | 0.621 ± 0.003 | 0.478 ± 0.003 | - |
| $D_{\perp} \left(\frac{mm^2}{s}\right)$ | 0.081 ± 0.006 | 0.087 ± 0.005 | 0.157 ± 0.011 | 0.179 ± 0.039 | 0.095 ± 0.001 |
| $e_{\perp} \left(\frac{W\sqrt{s}}{m^2K}\right)$ | 710 ± 5 | 708 ± 9 | 980 ± 6 | 746 ± 2 | 588 ± 3 |

[1] $c_p$ errors are estimated as 5% of the measured values.

## S2.7 Parallel resistor effective medium behavior of $k_{\parallel}$

When comparing the in-plane thermal conductivity of various types of Hectorite Bragg stacks, a linear dependence on the nanosheet volume fraction $\phi_{\text{sheet}}$ is observed. In fact, the in-plane conductivity is well described by a linear interpolation of the conductivities of pure nanosheets and pure interlayer material. This behavior corresponds to a parallel resistor effective medium.

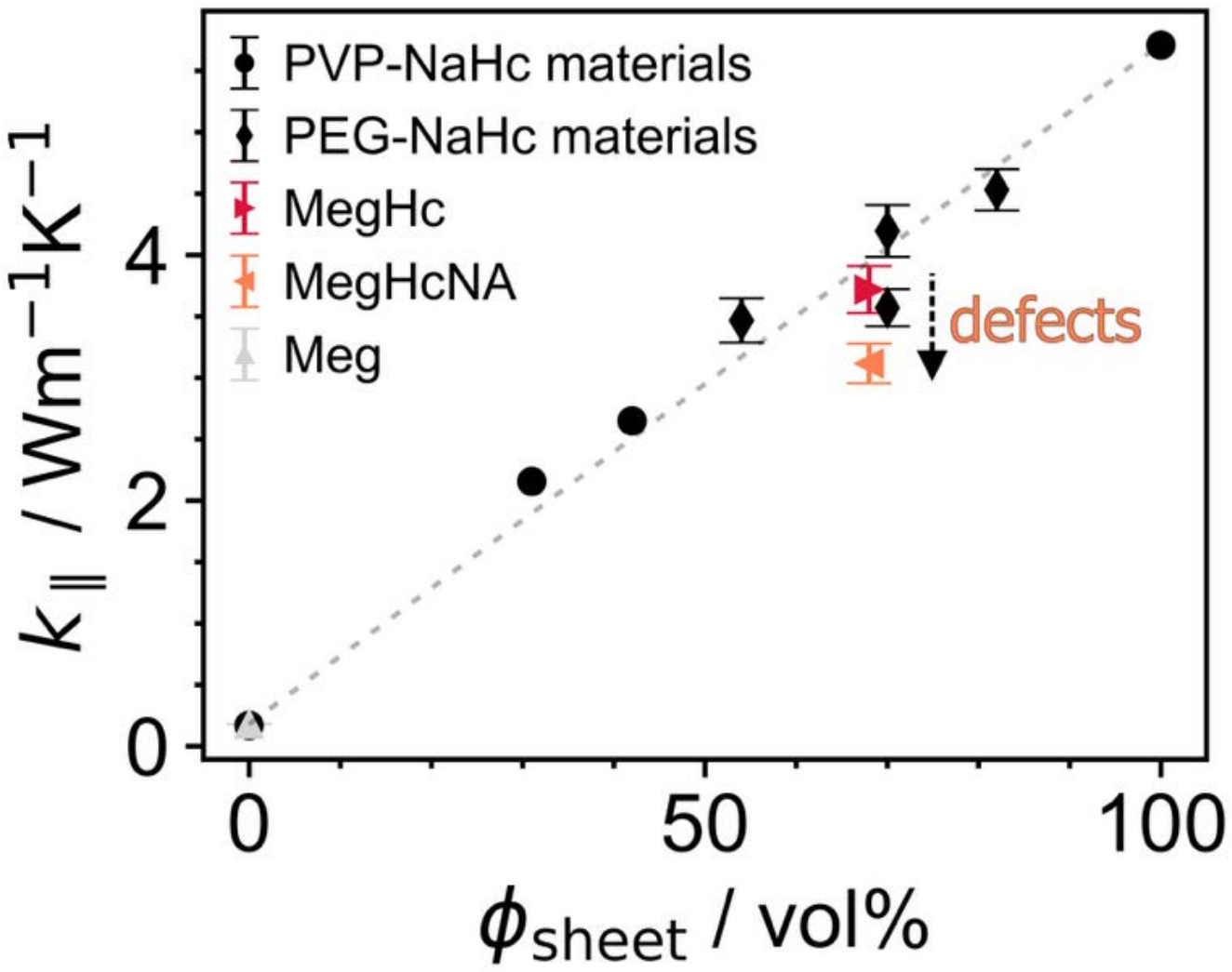



Fig S6: In-plane thermal conductivity of various Hectorite Bragg Stack materials. Black data points are taken from Wang *et al.*[8] and Dörres *et al.*[9]. The dashed line indicates the expected trend for parallel resistor effective medium behavior.

# S3 Brillouin Light Spectroscopy

To complement the thermal conductivity measurements, we investigated the acoustic anisotropy of the materials by employing Brillouin light scattering (BLS) spectroscopy. Spontaneous BLS is an all-optical, contactless, non-destructive technique that probes thermally populated GHz acoustic phonons. With visible light excitation, the probed acoustic wave numbers span $q \approx 0.004–0.04$ $nm^{-1}$, corresponding to phonon wavelengths of 157–1570 nm, much larger than the characteristic interatomic distances.[10,11]

A characteristic feature of layered two-dimensional (2D) materials, and of the Bragg stacks assembled from them, is the pronounced anisotropy of their acoustic and elastic properties.[8,9] To investigate this directional dependence, we employed BLS in backscattering (BS) and 90A geometries to probe acoustic phonons propagating normal and oblique to the film plane, and along the film plane, respectively (section S3.1). Furthermore, the transparency of the films at the excitation wavelength of 532 nm allows the majority of the scattering processes to occur throughout the volume of the films, along the path of the refracted incident beam, rather than only at their surface.[12] In BS, the incident and the probed scattered beam propagate along the same path but in the opposite direction. Reflections of the primary incident light beam from the back surface of the film can introduce additional secondary incident beams and, thereby, additional scattering contributions in both geometries, giving rise to artificial transmission (a-T) signals in BS and artificial backscattering (a-BS) signals in 90A measurements. The angle resolved dispersion of the modes observed in a-T enables derivation of the in-plane acoustic velocities, whose values are independent of the anisotropic refractive indices of the sample and tolerant to calibration errors. In 90A measurements, the incident and scattered beams subtend 90° outside the sample.[13,14] When the surface of the sample is oriented at 45° to the incident and scattered beams, the wavevector momentum conservation principles dictate that the measured phonon wave vector, **q**, corresponds to the in-plane acoustic velocity modes, again independent of the refractive index (Section S3.1). In combination with these in-plane velocities, BS measurements on the film edge yield the anisotropic refractive indices $n_1$ and $n_3$ (Table S2). Using these refractive indices, the velocities of phonons propagating at oblique and perpendicular angles to the film plane (001) can be extracted from BS measurements of the film faces. Each measurement geometry resolves different bulk acoustic phonon modes, depending on if the polarizations of the incident and scattered light are set to vertical (V) or horizontal (H) polarization.

## S3.1 BLS Measurements

According to the principle of momentum conservation, the phonon wave vector is defined as $\mathbf{q} = \mathbf{k}_{\mathrm{i}} - \mathbf{k}_{\mathrm{s}}$, where $\mathbf{k}_{\mathrm{i}}$ and $\mathbf{k}_{\mathrm{s}}$ are the wave vectors of the incident and scattered light, respectively, and its magnitude $q$ depends on the scattering geometry. The case where incident and scattered beams propagate along the same path is referred to as backscattering geometry (BS). For samples that are transparent at the chosen excitation wavelength, this applies to both inside and outside of the sample. For BS, $q = 4\pi n/\lambda$, where $\lambda$ is the excitation wavelength and $n$ is the effective refractive index, consisting of proportional contributions of $n_1$ and $n_3$, depending upon the polarization of the incident and scattered light. The direction of $\mathbf{q}$ in BS can span across the (100) or (010) plane, but it is limited at higher angles due to the refraction of the incident beam (Snell’s law). We placed the films on a mirror substrate to facilitate the reflection of the refracted incident beam at the film-mirror interface, thus enhancing the a-T signal intensities in the BS geometry to obtain in-plane acoustic velocities. (Fig. S10). To corroborate the results from a-T, we performed 90A measurements that served as an alternative determination of the in-plane velocities (Fig. S7). In the 90A geometry, $\mathbf{q}$ lies in the plane of the film and $q = (4\pi/\lambda)\sin\beta$, with $\beta$ being the incident angle, is independent of the refractive index. The 90A configuration with a scattering angle of $90°$ $(\beta = 45°)$ leads to $q = 2\sqrt{2}\,\pi/\lambda$.[15]

The BLS spectra were recorded with a high-resolution six-pass tandem Fabry–Pérot (TFP) interferometer (JRS Instruments, Switzerland), using a laser source with a wavelength of $\lambda = 532$ nm. For the film edge measurements, clean edges were obtained by cracking the films under liquid nitrogen. For both scattering geometries arranged (BS and 90A), a 10x microscope objective was used for focusing the incident light and collecting the scattered light. However, in the BS with mirror substrate, due to mechanical constraints, the microscope objective was replaced with a converging lens of 50 mm working distance. The polarization of the incident and scattered light was selected to be either V or H with respect to the scattering plane, providing polarized (VV and HH) and depolarized (VH) spectra. The polarized spectra were dominated by the QL (quasi-longitudinal) and QT (quasi-transverse) modes, whereas the depolarized spectra showcased significant emergence of the PT (pure-transverse) modes, similar to references[8, 9]. The laser power was adjusted between 10 and 100 mW. The frequency shifts of the observed modes were obtained by fitting the spectral peaks with Lorentzian line shapes, and the sound velocities were computed as $v = 2\pi f/q$. All measurements were performed under ambient laboratory conditions at a relative humidity of 50 ± 5%.

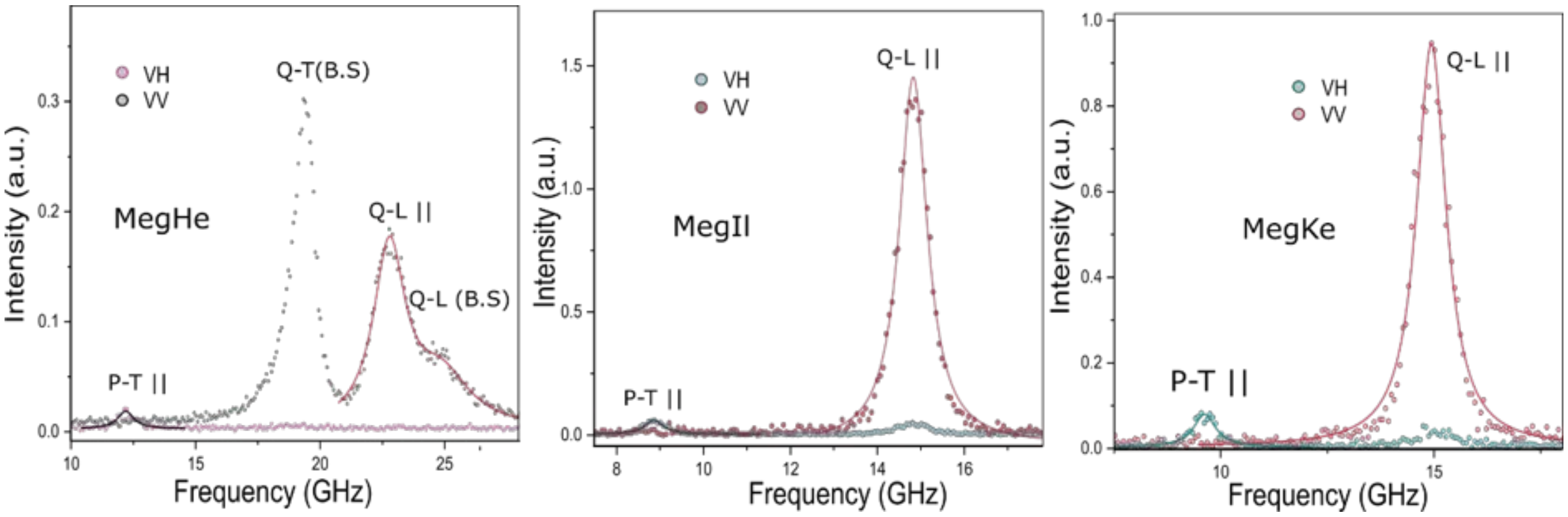


Fig S7: 90A geometry spectra in VV and VH polarization for all three Bragg stacks. The peaks used to extract the in-plane (||) velocities are Q-L || (quasi-longitudinal) and P-T || (pure-transverse). The two extra peak Q-T (BS) and Q-L (BS) arising in the spectrum of MegHc correspond to the artificial backscattering (BS) of the phonon modes traversing across the stacking planes ($\beta = 45°$), where $\beta$ is the incident angle.

## S3.2 Linear elastic framework for transversely isotropic systems

For elastic analysis, the Bragg stacked films were treated as possessing transversely isotropic moduli of elasticity, with a symmetry axis normal to the film’s isotropic plane (3-axis, [001]). Propagation of acoustic waves in such a medium is described by the Christoffel equation[16] :

$$(\Gamma_{ik} - \rho v^2 \delta_{ik}) u_k = 0, \qquad \Gamma_{ik} = \sum_{j=1}^{3} \sum_{l=1}^{3} C_{ijkl} \; l_j l_l \tag{S2}$$

where $\rho$ is the effective mass density, $v$ is the sound velocity, $u_k$ are the components of the displacement vector (eigenvector; summation over $k$ implied), $l_j$ are the components of the unit vector along the propagation direction, $C_{ijkl}$ are the elements of the fourth-rank elastic tensor, and $\delta_{ik}$ is the Kronecker delta. While a general anisotropic material has 21 independent elastic constants, transverse isotropy reduces this number to five, equivalent to that of the hexagonal crystal system’s elastic stiffness tensor matrix. In Voigt notation, this elastic stiffness tensor $C_{ij}$ takes the form:

$$\boldsymbol{C_{ij}} = \begin{pmatrix} C_{11} & C_{12} & C_{13} & 0 & 0 & 0 \\ C_{12} & C_{11} & C_{13} & 0 & 0 & 0 \\ C_{13} & C_{13} & C_{33} & 0 & 0 & 0 \\ 0 & 0 & 0 & C_{44} & 0 & 0 \\ 0 & 0 & 0 & 0 & C_{44} & 0 \\ 0 & 0 & 0 & 0 & 0 & \dfrac{C_{11} - C_{12}}{2} \end{pmatrix} \tag{S3}$$

Owing to this symmetry, as mentioned earlier, only $\mathbf{q}$ vectors in one plane containing the symmetry axis need to be considered, so that the propagation direction is fully defined by the angle $0^\circ \leq \alpha \leq 90^\circ$ between $\mathbf{q}$ and the film normal. Backscattering on the film face covers $0^\circ \leq \alpha < 90^\circ$, whereas edge backscattering, the 90A geometry, and the a-T branches correspond to $\alpha = 90^\circ$. For each direction, there exist one QL and one QT mode, observed in the polarized configurations, and one PT mode, observed in the depolarized configuration. Their respective sound velocities are given by

$$v_{\mathrm{QL}}(\alpha) = \sqrt{\frac{-A_1 + \sqrt{A_1^2 - 4A_2}}{2\rho}}, \quad v_{\mathrm{QT}}(\alpha) = \sqrt{\frac{-A_1 - \sqrt{A_1^2 - 4A_2}}{2\rho}}, \quad v_{\mathrm{PT}}(\alpha) = \sqrt{\frac{A_3}{\rho}} \tag{S4}$$

where,

$$A_1 = -(C_{11} \sin^2 \alpha + C_{33} \cos^2 \alpha + C_{44}) \tag{S5}$$

$$A_2 = C_{11}C_{44} \sin^4 \alpha + \sin^2 \alpha \cos^2 \alpha \, (C_{11}C_{33} - C_{13}^2 - 2C_{13}C_{44}) + C_{33}C_{44} \cos^4 \alpha \tag{S6}$$

$$A_3 = C_{66} \sin^2 \alpha + C_{44} \cos^2 \alpha \tag{S7}$$

These elastic stiffness coefficients were obtained via nonlinear $\chi^2$ fitting of the measured velocity dispersions of several phonon modes $v(\alpha)$ with Equations (S4)–(S7), where $\chi^2$ is defined as:

$$\chi^2 = \sum_i \frac{\left[v_{i,\mathrm{fit}}(C_{11}, C_{12}, C_{13}, C_{33}, C_{44}, \alpha) - v_{i,\mathrm{exp}}(\alpha)\right]^2}{\left(\Delta v_{i,\mathrm{exp}}\right)^2} \tag{S8}$$

Here, $v_{i,\mathrm{fit}}$ and $v_{i,\mathrm{exp}}$ are the fitted and experimental phonon velocities, respectively. $\Delta v_{i,\mathrm{exp}}$ is the uncertainty of the measured velocity of an individual mode $i$, estimated by considering the uncertainties of the measured angles, refractive indices, and phonon frequencies. The summation runs over all experimental sound velocities. Physically admissible solutions must satisfy the conditions $C_{11} > C_{12}, C_{44} > 0, C_{66} > 0$ and $C_{33}(C_{11} + C_{12}) > 2C_{13}^2$, which ensure positive Young’s and shear moduli.[17] Since experimental data are available for all QL, QT, and PT modes, the five stiffness constants are determined uniquely (Tab. S2), and their uncertainties follow from the fitting procedure.[18]

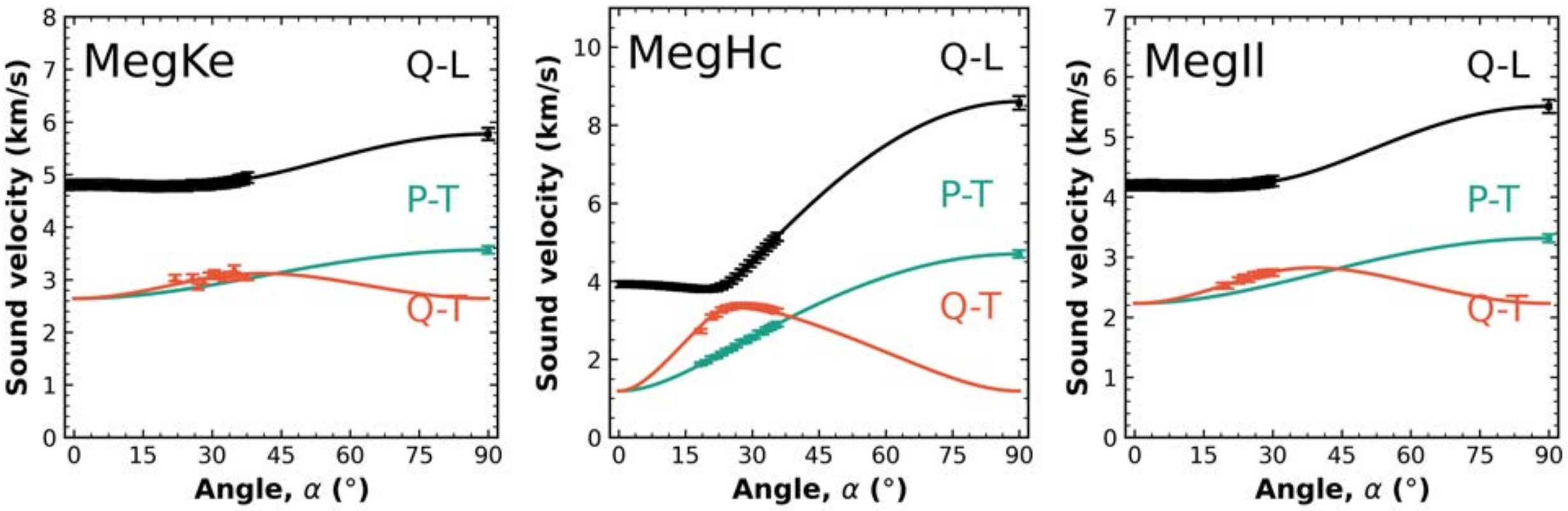

Fig S8: Modeled velocity dispersion for each film, calculated with Equations (S4)–(S7) using the fitted elastic stiffness constants (Tab. S2) for $\alpha$ from $0° - 90°$. Here, $\alpha = 0°$ corresponds to cross-plane propagation and $\alpha = 90°$ to in-plane propagation. The markers are experimental data points, with the measured frequencies converted to sound velocities.

Table S2: Elastic Constants evaluated with non-linear $\chi^2$ fitting along with mass densities and anisotropic refractive indices $n_1$ along the $[100]$ direction parallel to the film plane and $n_3$ along the $[001]$ direction normal to that isotropic plane.

| Sample | $\rho$ ($kg/m^3$) | $C_{11}$ (GPa) | $C_{12}$ (GPa) | $C_{13}$ (GPa) | $C_{33}$ (GPa) | $C_{44}$ (GPa) | $C_{66}$ (GPa) | $n_1$ [100] | $n_3$ [001] |
| --- | --- | --- | --- | --- | --- | --- | --- | --- | --- |
| MegKe | 2043 | 68.0 ± 2.7 | 16.0 ± 2.9 | 16.4 ± 0.4 | 47.2 ± 1.8 | 14.2 ± 0.4 | 25.9 ± 1.0 | 1.417 | 1.401 |
| MegIl | 1801 | 54.6 ± 2.1 | 15.1 ± 2.3 | 12.0 ± 0.5 | 31.6 ± 1.2 | 8.9 ± 0.3 | 19.7 ± 0.7 | 1.532 | 1.535 |
| MegHc | 2204 | 163.1 ± 6.4 | 65.8 ± 6.7 | 9.8 ± 0.7 | 33.9 ± 1.3 | 3.1 ± 0.1 | 48.6 ± 1.9 | 1.531 | 1.512 |

Table S3: Modeled Acoustic velocities of the phonons in the Bragg stack films derived from the fitted elastic constants.[*]

| Sample | $v_{QL}^{\parallel}$ (m/s) | $v_{PT}^{\parallel}$ (m/s) | $v_{QT}^{\parallel}$ (m/s) | $v_{QL}^{\perp}$ (m/s) | $v_{T}^{\perp}$ (m/s) | $v_{QL}^{\parallel} / v_{QL}^{\perp}$ |
| --- | --- | --- | --- | --- | --- | --- |
| MegKe | 5769 ± 114 | 3561 ± 68 | 2636 ± 37 | 4807 ± 91 | 2636 ± 37 | 1.20 |
| MegIl | 5506 ± 105 | 3307 ± 58 | 2223 ± 37 | 4189 ± 79 | 2223 ± 37 | 1.31 |
| MegHc | 8602 ± 168 | 4696 ± 91 | 1186 ± 19 | 3922 ± 75 | 1186 ± 19 | 2.19 |

*Notations: $v_{QL}^{\parallel}$ : Quasi-longitudinal in-plane ($\alpha = 90°$) velocity; $v_{QT}^{\parallel}$ : Quasi-transverse in-plane velocity; $v_{PT}^{\parallel}$ : Pure-transverse in-plane velocity; $v_{QL}^{\perp}$ : Quasi-longitudinal cross-plane ($\alpha = 0°$) velocity; $v_{T}^{\perp}$ : Quasi/Pure-Transverse cross-plane velocity

# S3.3 Mechanical anisotropy

Table S4: Engineering mechanical properties of the Bragg stack films. $E_{\parallel}$ and $E_{\perp}$ are the Young’s moduli parallel and perpendicular to the film plane, respectively. $G_{13}$ and $G_{23}$ are the sliding shear moduli, and $G_{12}$ is the torsional shear modulus. $\nu_{31}$, $\nu_{32}$, and $\nu_{12}$ are the Poisson’s ratios, where $\nu_{ij}$ is the strain produced along the $j$ direction by a stress applied along the $i$ direction.

| Sample | $E_{\parallel}$ (GPa) | $E_{\perp}$ (GPa) | $\frac{E_{\parallel}}{E_{\perp}}$ | $G_{13} = G_{23}$ (GPa) | $G_{12}$ (GPa) | $\nu_{31} = \nu_{32}$ | $\nu_{12}$ |
| --- | --- | --- | --- | --- | --- | --- | --- |
| MegKe | 60.6 ± 2.9 | 40.8 ± 1.9 | 1.48 | 14.2 ± 0.5 | 25.9 ± 1.1 | 0.195 ± 0.011 | 0.166 ± 0.048 |
| MegIl | 47.8 ± 2.5 | 27.5 ± 1.3 | 1.73 | 8.9 ± 0.3 | 19.7 ± 0.7 | 0.173 ± 0.011 | 0.210 ± 0.048 |
| MegHc | 135.5 ± 9.1 | 33.0 ± 1.3 | 4.10 | 3.1 ± 0.1 | 48.6 ± 1.9 | 0.043 ± 0.004 | 0.393 ± 0.045 |

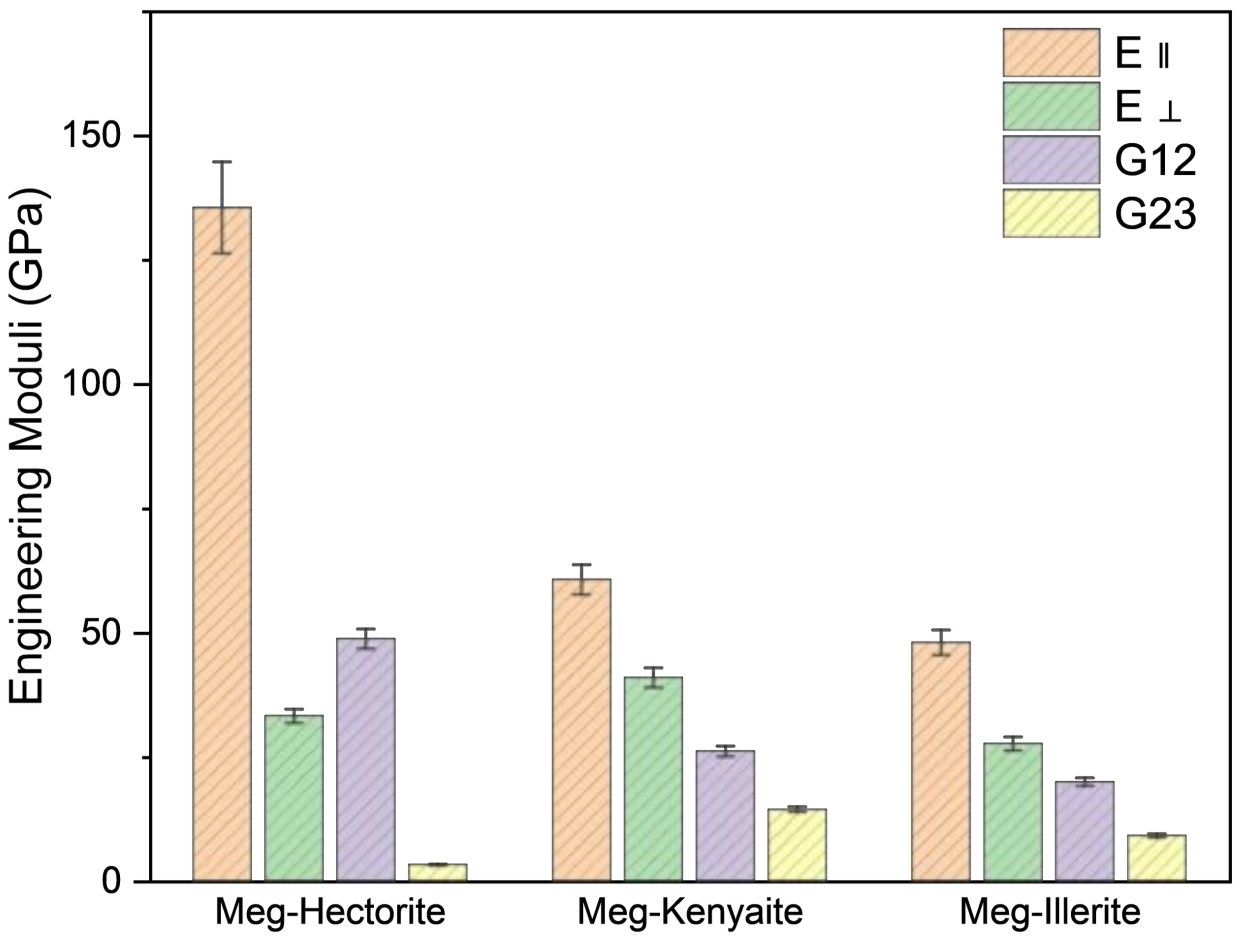

Fig S9: Comparison of the four engineering moduli from Tab. S4 for Meg-Hectorite (MegHc), Meg-Illerite (MegIl) and Meg-Kenyaite (MegKe).

# S3.4 Angle resolved BLS backscattering spectra (heat map)

**MegHc**

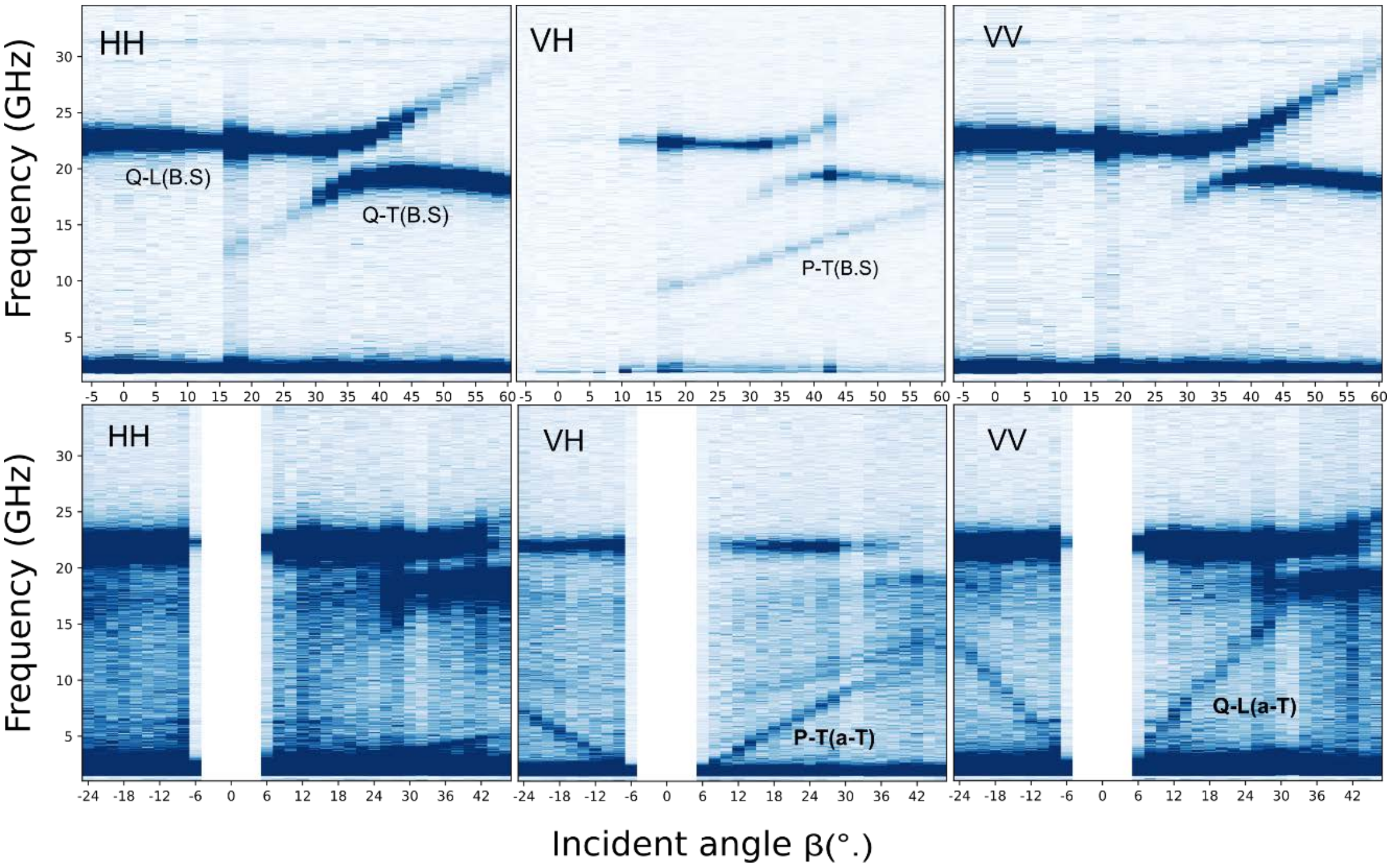

**MegII**

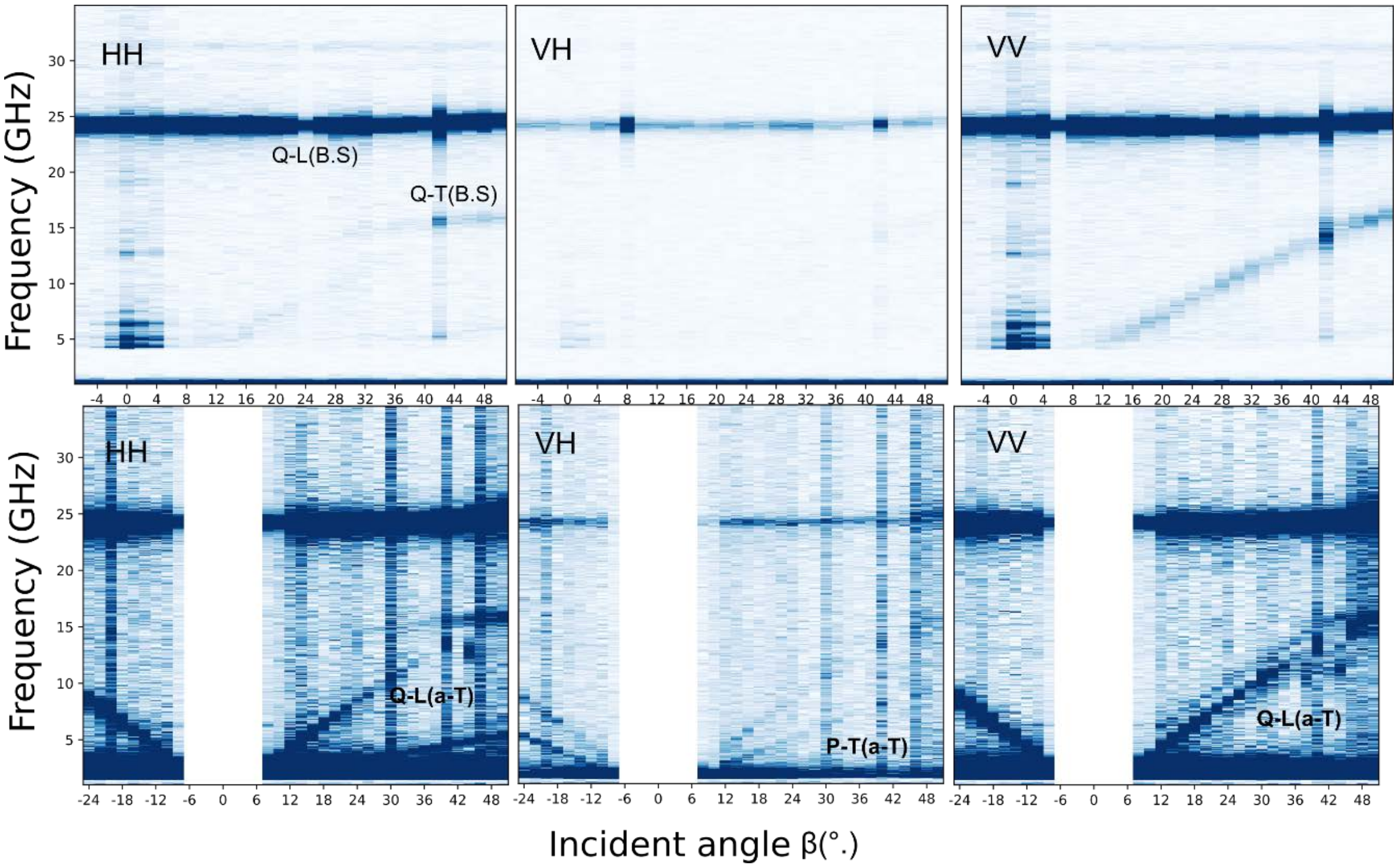

**MegKe**

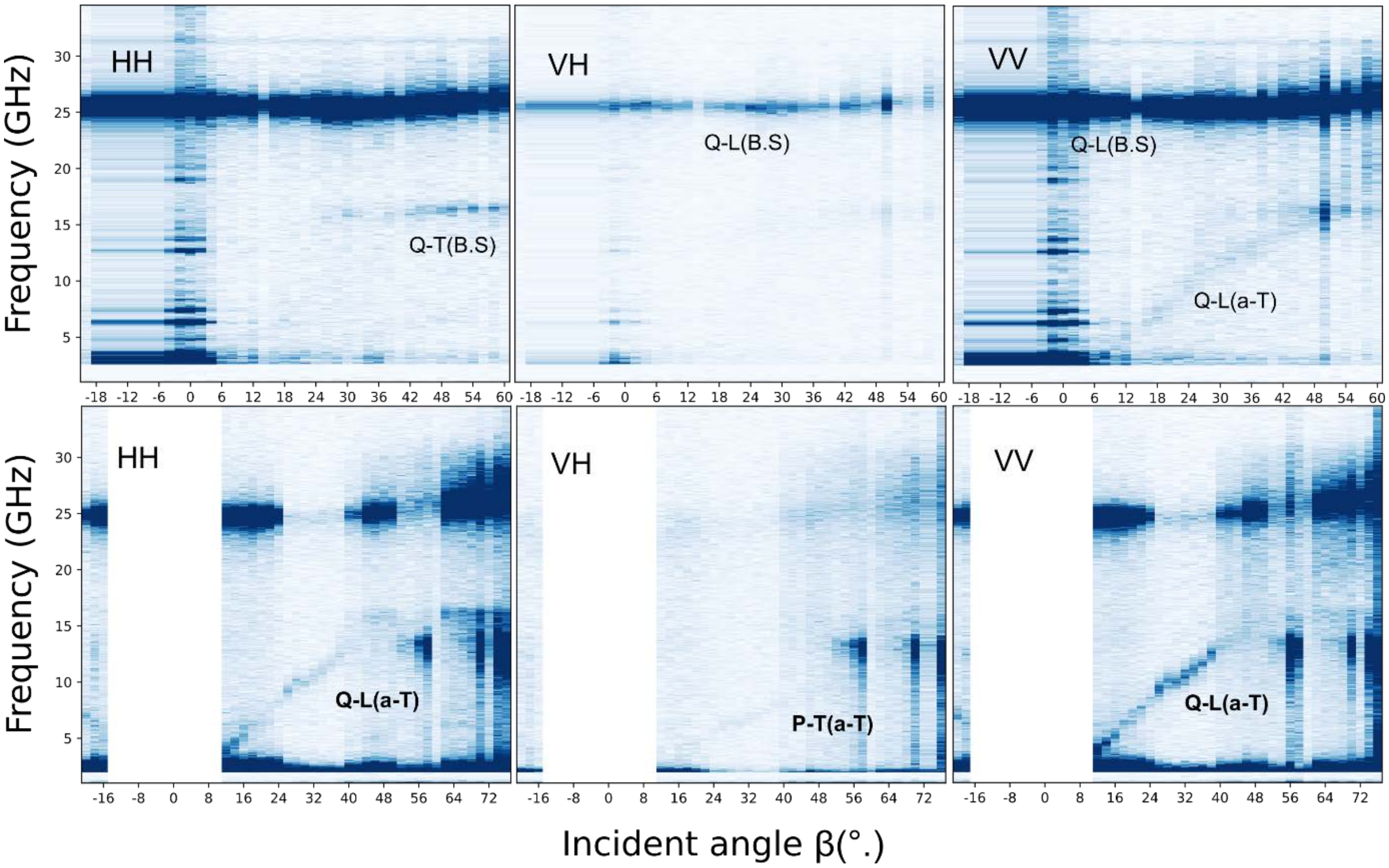

Fig S10: Heat maps of the angle-resolved BLS spectra in backscattering geometry from 1 to 35 GHz and for VV, HH and VH polarization, recorded without (top row) and with (bottom row) a mirror substrate to facilitate internal reflection of incident light. Roughly the upper and the lower half of each spectrum corresponds to the modes obtained from BS and a-T, respectively. The a-T branches are visibly enhanced in the measurements with the mirror substrate (bottom row).